\documentclass{jpp}

\usepackage{color,soul}
\usepackage{cancel}
\usepackage{slashed}

\usepackage{graphicx}
\usepackage{epstopdf, epsfig}
\usepackage{amsmath,amsfonts,amssymb}
\usepackage{booktabs}
\usepackage{mathrsfs}
\usepackage{tabularx}
\usepackage[normalem]{ulem}
\usepackage{hyperref}
\hypersetup{
    colorlinks=true,
    linkcolor=blue,
    citecolor=blue,
    urlcolor=blue
}
\usepackage{tikz}
\usetikzlibrary{arrows.meta,decorations.markings,calc,positioning}

\newtheorem{proposition}{Proposition}
\newcommand{\be}[1]{\begin{equation} \label{#1}}
\newcommand{\ee}{\end{equation}}

\newcommand{\bea}{\begin{eqnarray}}
\newcommand{\eea}{\end{eqnarray}}

\newcommand{\qarrow}{\quad\rightarrow\quad}

\shorttitle{Non-ideal magnetic flux ropes}
\shortauthor{H.-C. Kim}

\title{Stationary non-ideal cylindrical flux ropes:
orthogonal decomposition, Maxwell locking and magnetic helicity}

\author{
Hyeong-Chan Kim\aff{1}
\corresp{\email{hckim@ut.ac.kr}}
}

\affiliation{
\aff{1}
School of Liberal Arts and Sciences,
Korea National University of Transportation,
Chungju 27469, Republic of Korea
}

\begin{document}

\maketitle

\begin{abstract}
We ask how a stationary cylindrical magnetic flux rope can sustain a field-aligned electric field while satisfying Maxwell's equations, and what this implies for its helical structure and magnetic helicity.  Since \(\boldsymbol E\cdot\boldsymbol B\neq0\), the electromagnetic field is algebraically nondegenerate and separates locally into two mutually orthogonal rank-two contributions.  For stationary, axisymmetric profiles on a finite annulus, the homogeneous Maxwell equations lock these contributions: the observable magnetic pitch, the azimuthal electromotive period and the axial electric drive determine the complementary-sector amplitude and radial--temporal mixing pointwise.  On every regular Lorentzian branch, the principal variables can be reconstructed locally from the two observable magnetic components and the two drive constants.  The resulting field carries a helical electric current and requires material force support, a parallel non-ideal response and external power.  A constant-conductivity example demonstrates a smooth regular branch supported by a non-negative isotropic pressure.  Only after an additional periodic axial identification do the fixed-radius surfaces become tori and the principal magnetic directions acquire winding classes.  On this periodic annulus, the generalized magnetic helicity is the oriented area traced by the accumulated axial and azimuthal fluxes.  Its principal-sector contributions are flux-weighted integrals of radial pitch shear, while their mutual contribution reduces, in a formal localized-shell limit, to the torus intersection pairing.  Because the magnetic field is stationary, the generalized helicity is time independent; the variation of the raw Chern--Simons integral is compensated by the evolving harmonic periods.  This is a balance specific to the periodic annulus, not a general helicity-conservation theorem for fields with \(\boldsymbol E\cdot\boldsymbol B\neq0\).
\end{abstract}

\section*{Notation}

\noindent
\begin{tabularx}{\linewidth}{@{}p{0.22\linewidth}X@{}}

\(F=G+H\)
&
total electromagnetic field and its two metric-orthogonal rank-two
principal contributions
\\[0.6ex]

\(A,B,C,h\)
&
radial profile functions defining the stationary cylindrical principal
pair; \(B(r)\) is a reconstruction variable, not the magnitude of the
observable magnetic field
\\[0.6ex]

\(a=A/B\)
&
principal-pair pitch parameter; the two sector magnetic pitches are
\(p_G=-1/a\) and \(p_H=r^{2}a\)
\\[0.6ex]

\(\mathcal B_{\phi},\mathcal B_{\chi}\)
&
observable azimuthal and axial components of the total magnetic field
\\[0.6ex]

\(k_{1},k_{2}\)
&
radial integration constants fixed by the electric drive:
\(k_{1}\) determines the azimuthal electromotive period, while
\(k_{2}\) is the axial electric drive and becomes an axial loop period
only after imposing \(\chi\sim\chi+L_{\chi}\)
\\

\end{tabularx}

\section{Introduction}
\label{sec:intro}

\subsection{The stationary rope with a parallel electric field}
\label{subsec:intro-problem}

Magnetic flux ropes are coherent current-carrying structures in which
magnetic field lines wind helically about a common axis.  In the
cylindrical description commonly used for laboratory and astrophysical
ropes, the magnetic field is tangent to nested cylinders,
\begin{equation}
    \boldsymbol B
    =
    B_{\phi}(r)\,\hat{\boldsymbol e}_{\phi}
    +
    B_{\chi}(r)\,\hat{\boldsymbol e}_{\chi},
    \label{fluxrope}
\end{equation}
where \(\phi\) and \(\chi\) denote the azimuthal and axial coordinates.
This geometry includes the screw pinch of laboratory plasma physics,
the large-aspect-ratio description of loop-voltage-driven plasma
columns, and local models of solar and interplanetary flux ropes~\citep{Lundquist1950,GoldHoyle1960,Filippov2015,
TitovDemoulin1999,Freidberg2014}.  Magnetic twist, electric current,
stress and helicity are closely connected in all of these settings.

Magnetic twist and principal-sector multiplicity are distinct.  A single rank-two electromagnetic two-form \(F\) can already describe a flux rope with helical magnetic field lines.  Here an \emph{electromagnetic contribution} means one complete rank-two two-form, such as \(G\) or \(H\) in the decomposition introduced below; it is neither a coordinate component nor an independent physical electromagnetic field or material flux tube.  The two-sector description becomes relevant here because the total field is rank four, equivalently \(F\wedge F\neq0\) or \(\boldsymbol E\boldsymbol{\cdot}\boldsymbol B\neq0\), rather than merely because its magnetic field is twisted.
For a stationary purely magnetic rope,
introduce the flux function $ \Psi'(r)=rB_{\chi}(r).$
The corresponding magnetic two-form is
\begin{equation}
    F_{\rm ideal}
    =
    d\Psi\wedge d\phi
    -
    B_{\phi}(r)\,dr\wedge d\chi .
    \label{eq:intro-ideal-rope}
\end{equation}
It is rank two, or simple, because $ F_{\rm ideal}\wedge F_{\rm ideal}=0.$
Electromagnetically, this means that its electric and magnetic parts
satisfy $\boldsymbol E\boldsymbol{\cdot} \boldsymbol B=0.$
The term \emph{simple} will be used below only in this algebraic sense.
It does not mean weakly twisted, and it does not by itself impose all
of the dynamical assumptions of ideal MHD.

The Gold--Hoyle rope~\citep{GoldHoyle1960},
\begin{equation}
    B_{\chi}
    =
    \frac{B_{0}}{1+q^{2}r^{2}},
    \qquad
    B_{\phi}
    =
    qrB_{\chi},
    \label{eq:intro-gold-hoyle-fields}
\end{equation}
provides a useful example.  Substitution into
Eq.~\eqref{eq:intro-ideal-rope} gives
\begin{equation}
    F_{\rm GH}
    =
    d\Psi\wedge
    \left(
        d\phi-q\,d\chi
    \right).
    \label{eq:intro-gold-hoyle-form}
\end{equation}
Thus a strongly helical magnetic field can still be represented by a
single rank-two field.  Its field-line geometry can be described using
Euler or flux potentials in the usual way~\citep{Newcomb1958,Stern1970}.

The class studied in this paper is distinguished by a non-vanishing parallel electric field,
\begin{equation}
    \boldsymbol E\boldsymbol{\cdot}\boldsymbol B\neq0.
    \label{eq:intro-parallel-electric}
\end{equation}
Parallel electric fields are observed in reconnection-generated and
kinetic-scale flux ropes, where they accompany field-aligned currents,
particle acceleration and electromagnetic energy conversion~\citep{Zhong2018,Du2025,WilmotSmith2009}.  
They can also be maintained by externally imposed voltages in stationary resistive plasma columns.

In electromagnetic two-form language,
$ \boldsymbol E\boldsymbol{\cdot}\boldsymbol B\neq0
    ~\Longleftrightarrow~
    F\wedge F\neq0.$
The field is then rank four, or nondegenerate, and cannot be represented
by a single simple two-form.  This is the algebraic reason that the
present non-ideal rope requires two rank-two contributions.

This statement concerns the particular non-ideal class satisfying
Eq.~\eqref{eq:intro-parallel-electric}.  We do not claim that every
departure from ideal MHD must have
\(\boldsymbol E\boldsymbol{\cdot}\boldsymbol B\neq0\).  Degenerate
ideal and force-free electromagnetic fields, including their
Euler-potential descriptions, are treated extensively in the existing
literature~\citep{Uchida1997,GrallaJacobson2014,GrallaIqbal2019}.

\subsection{Physical meaning of the two principal sectors}
\label{subsec:intro-decomposition}

A rank-four electromagnetic field possesses two mutually
metric-orthogonal principal planes, one timelike and one spacelike.
Accordingly, it can be written locally as
\begin{equation}
    F=G+H,
    \qquad
    H=\rho\,{\star G},
    \label{eq:intro-principal-frame}
\end{equation}
where \(G\) and \(H\) are rank-two fields supported on the two
principal planes and \(\rho\) is their relative amplitude.  The
principal planes are selected by the electromagnetic field and the
spacetime metric; their orthogonality is therefore not an additional flux-rope
modelling assumption~\citep{PenroseRindler1984}.

We call \(G\) and \(H\) the two \emph{principal sectors} of \(F\).
A sector is not a coordinate component of \( F\), and the two
sectors are not simply the electric and magnetic parts measured by an
observer.  Each is a complete rank-two electromagnetic contribution and therefore satisfies $\boldsymbol E_G\boldsymbol{\cdot}\boldsymbol B_G
    =\boldsymbol E_H\boldsymbol{\cdot}\boldsymbol B_H=0$.
Relative to a chosen observer, it contributes its own electric and
magnetic fields, either of which may vanish in a special limit.
Nevertheless, the completed field may satisfy $\boldsymbol E\boldsymbol{\cdot}\boldsymbol B
    =
    \boldsymbol E_G\boldsymbol{\cdot}\boldsymbol B_H
    +
    \boldsymbol E_H\boldsymbol{\cdot}\boldsymbol B_G
    \neq0.$
The non-ideal invariant is therefore produced by cross-sector
pairings, rather than by either rank-two contribution in isolation.
The physical field decomposition is illustrated in Fig.~\ref{fig:decomposition-schematic}.

The decomposition is algebraic and does not by itself impose Maxwell's
equations.  The physical field must also obey the homogeneous Maxwell
equations, $ dF=dG+dH=0.$
In the configurations studied below, the two sectors are generally not
closed separately:
\begin{equation}
    dG=-dH\neq0.
    \label{eq:intro-sector-nonclosure}
\end{equation}
Neither \(dG\) nor \(dH\) represents a physical magnetic-monopole
current.  They are internal bookkeeping quantities associated with
the variation of the two sector planes; only their cancellation in
the total field is physical.

The integrability conditions for the individual sectors, the
obstruction to such a cancellation when both principal kernels are
Frobenius integrable, and the general local principal-completion
problem are developed in the companion paper
\citep{KimPrincipal2026}. In particular, a non-trivial cancellation
of the form~\eqref{eq:intro-sector-nonclosure} requires at least one
principal kernel to be non-integrable. In physical terms, at least
one sector fails to define a foliation by coherent flux surfaces. On
the regular two-helix branch of the radially dependent cylindrical
ansatz used here, this non-integrability is diagnosed by radial shear
of the sector's helical direction. We refer to the resulting
sector-plane non-integrability as \emph{anholonomy}.

These general mathematical results are not rederived here. Instead,
we use them to determine what the principal-sector geometry implies
for the magnetic pitch, electric field, current, material support,
Poynting transport and helicity of a stationary cylindrical plasma
rope.

\subsection{Model assumptions and scope}
\label{subsec:intro-scope}

The physical model developed below is a stationary, axisymmetric plasma column in flat cylindrical spacetime.  The radial domain is a finite annulus \(r_{1}\leq r\leq r_{2}\); all profile functions depend only on \(r\), and both the electric and magnetic fields are tangent to the cylinders \(r=\mathrm{const.}\).  The two principal contributions are specified directly as a finite metric-conjugate pair.  No seed field, perturbative deformation, or proximity to a reference flux tube is assumed.

Within this ansatz, imposing the homogeneous Maxwell equations \(dF=0\) produces the stationary locking relation of Proposition~\ref{prop:stationary-locking}.  This relation is specific to the cylindrical symmetry, radial dependence and principal-pair form introduced in \S\ref{subsec:stationary-principal-pair}; it is not claimed for arbitrary flux ropes. 
The assumptions required for the successive results are summarized in table~\ref{tab:scope}.
\begin{table}
\vspace{-12pt}
\centering
\caption{ Scope of the results and assumptions required at each stage. }
\label{tab:scope}
\begin{tabularx}{\linewidth}{@{}p{0.36\linewidth}X@{}}
\toprule
Result
&
Assumptions required
\\
\midrule

Local principal decomposition
&
A rank-four electromagnetic field on a Lorentzian four-manifold.  This algebraic result is independent of cylindrical symmetry and plasma modelling~\citep{PenroseRindler1984,KimPrincipal2026}.
\\[0.6ex]

Stationary Maxwell locking
&
Flat cylindrical spacetime, stationarity, axisymmetry, radial profile dependence and the principal-pair ansatz of~\S\ref{subsec:stationary-principal-pair}
\\[0.6ex]

Current and material support
&
The current follows from the inhomogeneous Maxwell equation.  Pressure balance and the resistive realization additionally use the constitutive and mechanical assumptions stated in~\S\ref{subsec:plasma-support}--\S\ref{subsec:resistive-electromagnet};
they provide admissible examples, not a unique plasma closure.
\\[0.6ex]

Winding and generalized helicity
&
a finite annulus together with the additional periodic identification
\(\chi\sim\chi+L_{\chi}\), imposed only in \S\ref{sec:compactification} and \S\ref{sec:helicity}.
\\[0.6ex]

Localized Intersection formula, Eq.~\eqref{eq:helicity-intersection-relation}
&
The preceding periodic geometry plus a formal delta-shell limit.  This limit exposes the intersection pairing but is not asserted to be a smooth principal-locked equilibrium.
\\
\bottomrule
\end{tabularx}
\vspace{-10pt}
\end{table}

The axial direction is therefore not assumed to be periodic in deriving the locking relation, the observable fields or their local material support.  Before the identification, the system may be interpreted as a straight finite plasma column with an axial voltage maintained at its ends.  Periodicity is introduced only for the winding and helicity analysis, where it provides a large-aspect-ratio surrogate for toroidal closure without including toroidal curvature.

The electromagnetic profiles obtained below belong to the familiar class of stationary cylindrical Maxwell fields.  The new result is their organization into two principal contributions: Maxwell closure becomes an algebraic locking between the two helical directions, the observable magnetic profile and the imposed electric drives.  This organization permits reconstruction of the principal variables and relates their local radial pitch shear to the global helicity structure of the periodically identified annulus.

\section{Stationary cylindrical principal pair and Maxwell locking}
\label{sec:stationary-pair-locking}
\label{sec:reference-and-completion}
\subsection{The stationary cylindrical principal pair}
\label{subsec:stationary-principal-pair}
\label{subsec:orthogonal-structure}

We work in cylindrical coordinates
\(x^{a}=(t,r,\phi,\chi)\) with the flat metric
\begin{equation}
    ds^{2}
    =
    -dt^{2}
    +dr^{2}
    +r^{2}d\phi^{2}
    +d\chi^{2},
    \label{metric}
\end{equation}
and orientation $\Omega:=dt\wedge dr\wedge d\phi\wedge d\chi>0.$
The configuration is stationary and cylindrically symmetric, and all
profile functions depend only on \(r\).  Both the electric and magnetic
fields will be tangent to the cylindrical surfaces.

The general mathematics of metric-conjugate rank-two sectors and
Bianchi-closed principal completion is developed in
\citet{KimPrincipal2026}.  
We now specify directly the finite stationary principal pair used
throughout the paper.
Introduce the one-form legs
\begin{align}
    \vartheta_G
    &:=
    dr+C(r)\,dt,
    &
    \beta_G
    &:=
    B(r)\,d\phi+A(r)\,d\chi,
    \label{eq:G-sector-legs}
    \\
    \vartheta_H
    &:=
    dt+C(r)\,dr,
    &
    \beta_H
    &:=
    B(r)\,d\chi-r^{2}A(r)\,d\phi.
    \label{eq:H-sector-legs}
\end{align}
The two rank-two sectors are defined by
\begin{eqnarray}
    G
    &:=&
    \vartheta_G\wedge\beta_G
    =
    \bigl(dr+C\,dt\bigr)
    \wedge
    \bigl(B\,d\phi+A\,d\chi\bigr),    \label{eq:G-stationary-sector}
    \\
    H
    &:=&
    h(r)\,\vartheta_H\wedge\beta_H
    =
    h(r)
    \bigl(dt+C\,dr\bigr)
    \wedge
    \bigl(B\,d\chi-r^{2}A\,d\phi\bigr).
    \label{eq:H-stationary-sector}
\end{eqnarray}
No profile in Eqs.~\eqref{eq:G-stationary-sector} and
\eqref{eq:H-stationary-sector} is assumed to be small.

The functions have a direct role in the cylindrical pair.  The ratio
\(A/B\) determines the helical direction carried by the first sector,
\(C\) describes a boost-like mixing of its radial and temporal legs,
and \(h\) gives the amplitude of the metric-conjugate sector.  The
quantity \(B(r)\) is a reconstruction variable and should not be
confused with the magnitude of the observable total magnetic field.

On any interval where \(B\neq0\), we introduce
\begin{equation}
    a(r):=\frac{A(r)}{B(r)}.
    \label{eq:normalized-pitch-a}
\end{equation}
The relation of \(a(r)\) to the observable magnetic pitches is derived
in \S\ref{sec:helical-fields}.

The two pairs of legs are mutually metric orthogonal: 
$ g^{-1}(\vartheta_G,\vartheta_H)=0$ and $g^{-1}(\beta_G,\beta_H)=0.$
Their norms are $g^{-1}(\vartheta_G,\vartheta_G)=1-C^{2},$
$ g^{-1}(\vartheta_H,\vartheta_H)=-(1-C^{2}),$
$ g^{-1}(\beta_G,\beta_G)= D/r^{2},$ and 
$ g^{-1}(\beta_H,\beta_H)= D,$
where
\begin{equation}
    D(r):=B^{2}(r)+r^{2}A^{2}(r).
\end{equation}
A regular Lorentzian splitting into one spacelike and one timelike
principal plane therefore requires
\begin{equation}
    \boxed{
    C^{2}<1,
    \qquad
    D>0.
    }
    \label{eq:C-subluminal}
\end{equation}
The first condition keeps the radial--temporal mixing subluminal.
The second excludes the trivial limit in which the first sector
vanishes.

With the orientation chosen above, the Hodge dual of \(G\) is
$  \star G
    =
    \tfrac{1}{r}\,
    \vartheta_H\wedge\beta_H.$
Consequently,
\begin{equation}
    \boxed{
    H=hr\,\star G.
    }
    \label{H:G}
\end{equation}
Thus \(G\) and \(H\) occupy metric-conjugate principal planes, with
relative principal amplitude $ \rho(r)=hr.$

The total electromagnetic field is $  F:=G+H.$
Since both sectors are simple,
\(G\wedge G=H\wedge H=0\), while
\begin{equation}
    F\wedge F
    =
    2G\wedge H
    =
    2h(1-C^{2})D\,\Omega.
    \label{eq:F-rank-four-cylindrical}
\end{equation}
Subject to Eq.~\eqref{eq:C-subluminal}, the total field is therefore
rank four wherever \(h\neq0\).  
The parallel electric field of the
completed configuration is produced by the coupling between the two
rank-two sectors.

\subsection{Maxwell closure and the stationary locking relation}
\label{subsec:maxwell-locking}

The principal-pair structure does not by itself guarantee that \(F\)
is an admissible electromagnetic field.  The homogeneous Maxwell
equations require Eq.~\eqref{eq:intro-sector-nonclosure}.
For the pair defined above, the exterior derivatives are
\begin{align}
    dG
    ={}&
    -(BC)'\,
    dt\wedge dr\wedge d\phi
    -(AC)'\,
    dt\wedge dr\wedge d\chi,
    \nonumber\\
    dH
    ={}&
    (hr^{2}A)'\,
    dt\wedge dr\wedge d\phi
    -(hB)'\,
    dt\wedge dr\wedge d\chi.
    \label{eq:dGH}
\end{align}
Hence \(dF=0\) is equivalent to the two radial equations $ (hr^{2}A)'=(BC)'$ and $(hB)'=-(AC)'.$
After one radial integration, $  hr^{2}A-BC=k_{1}$ and $ hB+AC=k_{2},$
where \(k_{1}\) and \(k_{2}\) are constants.  Using
\(A=aB\), these equations form a pointwise algebraic system for the
two combinations $  \eta:=hB$ and $\Lambda:=BC.$
Solving it gives the central stationary locking relation.

\begin{proposition}[Stationary principal-sector locking]
\label{prop:stationary-locking}
Let \(G\) and \(H\) be given by
Eqs.~\eqref{eq:G-stationary-sector} and
\eqref{eq:H-stationary-sector}, with all profiles depending only on
\(r\).  Then \(F=G+H\) satisfies \(dF=0\) if and only if
\begin{equation}
    \boxed{
    hB
    =
    \frac{k_{2}+k_{1}a}
         {1+r^{2}a^{2}},
    \qquad
    BC
    =
    \frac{k_{2}r^{2}a-k_{1}}
         {1+r^{2}a^{2}},
    }
    \label{eq:C-from-A-B}
\end{equation}
for $B \neq 0$.
Thus the principal-sector amplitude \(hB\) and the radial-mixing
combination \(BC\) are fixed pointwise once the pitch profile
\(a(r)\), the radial profile \(B(r)\), and the two drive constants are
specified.
\end{proposition}

The electric interpretation of these constants is given in
\S\ref{subsec:global-support}: \(k_{1}\) fixes the azimuthal electromotive period, whereas
\(k_{2}\) is the axial electric drive before compactification.  Thus, within the present
stationary cylindrical ansatz, Maxwell closure fixes \(hB\) and \(BC\) pointwise from
\(a\), \(B\), and the two drive constants.

Accordingly, the stationary locking relation can be stated as follows:
once the magnetic pitch profile and the two electric drives are
specified, Maxwell closure fixes the amplitude of the conjugate
principal sector and the radial--temporal mixing at every radius.  The
locking is algebraic rather than differential after the two Maxwell
equations have been integrated.

This result is specific to the stationary, radially dependent
cylindrical pair.  It is not a general relation for arbitrary flux
ropes, nor is it the general kinematic locking relation derived in~\citet{KimPrincipal2026}.  The latter follows from metric conjugacy
before imposing a particular field equation.  Equation~\eqref{eq:C-from-A-B} is instead the additional profile locking imposed
by the homogeneous Maxwell equations in the present cylindrical
geometry.
Electric charge and current are determined separately from the inhomogeneous Maxwell equation in~\S\ref{sec:helical-fields}.

If \(k_{1}=k_{2}=0\), Eq.~\eqref{eq:C-from-A-B} gives $hB=BC=0.$
For \(B\neq0\), this implies \(h=C=0\), and the field reduces to a
single stationary rank-two magnetic sector.  A stationary rank-four
solution within the present ansatz therefore requires a non-vanishing
electric drive.  Nonzero \(k_{1}\) or \(k_{2}\) is necessary, although
the local nondegeneracy condition \(h\neq0\) must still be checked
throughout the chosen radial domain.

\subsection{Radial pitch shear and sector anholonomy}
\label{subsec:anholonomy}

The general relation between principal-sector integrability,
anholonomy and Bianchi closure is established in
\citet{KimPrincipal2026}.  In the present cylindrical pair, the
corresponding diagnostics reduce to radial pitch-shear expressions
that can be read directly from the profiles.

Using Eq.~\eqref{eq:dGH}, one obtains
\begin{align}
    \beta_G\wedge dG
    &=
    -CB^{2}a'\,\Omega,
    \qquad
    \beta_H\wedge dH
    =
    -hB^{2}
    \left(r^{2}a\right)'\Omega.
    \label{eq:shear-diagnostic}
\end{align}
We therefore define the anholonomies
\begin{equation}
    \boxed{
    q_G(r)
    :=
    -CB^{2}a',
    \qquad
    q_H(r)
    :=
    -hB^{2}
    \left(r^{2}a\right)'.
    }
    \label{eq:shear-condition}
\end{equation}
These quantities measure the failure of the two principal planes to
remain integrable as their helical directions vary across the annulus.
The pitches are derived in Eq.~\eqref{eq:H-sector-pitch} later.
Thus \(q_G\) is controlled by the radial shear of \(a\), or
equivalently of the first-sector pitch, while \(q_H\) is controlled by
the radial shear of the conjugate pitch \(r^{2}a\).

Pitch shear alone is not sufficient to produce nonzero anholonomy.
For the \(G\) sector it must be accompanied by nonzero
radial--temporal mixing \(C\), whereas for the \(H\) sector the
conjugate amplitude \(h\) must be nonzero.  Assuming \(B\neq0\),
\begin{align}
    q_G\neq0
    &\quad\Longleftrightarrow\quad
    C\neq0
    \ \text{and}\ 
    a'\neq0,
    \\
    q_H\neq0
    &\quad\Longleftrightarrow\quad
    h\neq0
    \ \text{and}\ 
    (r^{2}a)'\neq0.
\end{align}
This qualification is important: a magnetic pitch may vary radially
while the corresponding rank-two sector remains integrable in a
degenerate limit such as \(C=0\).

Combining Eq.~\eqref{eq:shear-condition} with the stationary locking
relation, both sectors are strictly anholonomic wherever
$ a'\neq0,$ $ (r^{2}a)'\neq0,$ $k_{2}r^{2}a-k_{1}\neq0,$ and $ k_{2}+k_{1}a\neq0.$
The Lorentzian signature condition~\eqref{eq:C-subluminal} additionally requires $\left|
    \frac{k_{2}r^{2}a-k_{1}}
         {B(1+r^{2}a^{2})}
    \right|
    <1.$
Limits in which one of the two anholonomy coefficients vanishes remain
admissible Maxwell fields; the corresponding sector simply becomes
integrable.  An explicit regular configuration for which both
coefficients remain nonzero throughout a finite annulus is constructed
in \S\ref{subsec:explicit-driven-solution} and
Appendix~\ref{app:constant-sigma-example}.

\medskip \noindent\textit{Related non-stationary branch.} ---
The algebraic locking relation~\eqref{eq:C-from-A-B} relies on
stationarity and radial dependence.  A related time-dependent helical
branch, in which the radial support is held fixed while the pitch
evolves, has been analyzed separately by \citet{KimGeoCollapse2026}.
In that branch Bianchi closure becomes a nonlinear conservation law
for the metric-weighted pitch, and compressive profiles may develop
finite-time characteristic crossings accompanied by principal-plane
anholonomy and current concentration.  That dynamical initial-value
problem is structurally distinct from the stationary branch considered
here and will not be pursued further.

\section{Electromagnetic fields, currents and material support}
\label{sec:helical-fields}

All coefficient functions depend on \(r\) alone, so the configuration is time independent.
It is stationary rather than static: a nonzero radial frame mixing carries a stationary Poynting flux, as quantified in \S\ref{subsec:plasma-support}.
The closure relation determines the electromagnetic field, not its sources. We now use \(d\star F=J_{\rm e}\) to obtain the physical current and then introduce explicit force-balance and constitutive assumptions for one admissible stationary realization.

\subsection{Observable fields and the sector contributions}
\label{subsec:completed-field-minimal-properties}

\begin{figure}
\centering
\begin{tikzpicture}[>=Latex,scale=.9]

\begin{scope}[xshift=0cm]
  \def\Rx{1.35}
  \def\Ry{0.42}
  \def\Hh{3.6}

  \draw[gray!55] (0,\Hh) ellipse ({\Rx} and {\Ry});
  \draw[gray!55] (-\Rx,0) -- (-\Rx,\Hh);
  \draw[gray!55] ( \Rx,0) -- ( \Rx,\Hh);
  \draw[gray!55] (-\Rx,0) arc (180:360:{\Rx} and {\Ry});
  \draw[gray!55,dashed] (-\Rx,0) arc (180:0:{\Rx} and {\Ry});

  \draw[gray!35] (0,\Hh) ellipse ({0.45*\Rx} and {0.45*\Ry});
  \draw[gray!35,dashed] (0,0) ellipse ({0.45*\Rx} and {0.45*\Ry});

  \draw[blue!75!black,very thick,->]
    plot[domain=0:660,samples=140,smooth,variable=\t]
    ({\Rx*cos(\t)},{\Ry*sin(\t)+0.35+2.9*\t/660});

  \draw[red!70!black,very thick,->,dash pattern=on 4pt off 2pt]
    plot[domain=0:340,samples=110,smooth,variable=\t]
    ({\Rx*cos(-\t+30)},{\Ry*sin(-\t+30)+0.55+2.5*\t/340});

  \node[blue!75!black,font=\small] at (0.98,2.02) {\(\boldsymbol B_G\)};
  \node[red!70!black,font=\small] at (-0.72,1.52) {\(\boldsymbol B_H\)};

  \draw[teal,very thick,->] (0.05,\Hh+0.75) arc (95:-160:{0.72*\Rx} and {0.72*\Ry});
  \node[teal,font=\small] at (0,\Hh+1.15)
       {\(\mathcal E_{\phi}=\oint_{S^{1}_{\phi}}\!E=-2\pi k_{1}\)};

  \draw[violet,very thick,->] (2.05,0.45) -- (2.05,3.1);
  \node[violet,font=\small,anchor=west] at (1.95,1.78)
       {\(E_{\hat\chi}=k_{2}\)};

  \draw[orange!85!black,very thick,->] (-\Rx,1.9) -- (-\Rx-0.75,1.9);
  \node[orange!85!black,font=\small,anchor=east] at (-\Rx-0.72,1.9) {\(S_{r}\)};

  \draw[blue!75!black,thick,->] (-1.62,-0.42) -- (-1.02,-0.42);
  \draw[red!70!black,thick,->]  ( 1.62,-0.42) -- ( 1.02,-0.42);
  \node[font=\scriptsize] at (0,-0.42) {\(dG+dH=0\)};

  \node[font=\small] at (0,-1.05) {(a) driven annular rope.};
\end{scope}

\begin{scope}[xshift=5.2cm,yshift=0.0cm]
  \draw[gray!45,fill=gray!5] (-0.2,-0.2) rectangle (4.7,3.5);
  \draw[->,gray!70] (1.5,0.35) -- (4.45,0.35)
       node[below,black,font=\small] {\(\hat{\boldsymbol e}_{\phi}\)};
  \draw[->,gray!70] (1.5,0.35) -- (1.5,3.30)
       node[left,black,font=\small] {\(\hat{\boldsymbol e}_{\chi}\)};

  \draw[blue!75!black,very thick,->] (1.5,0.35) -- (3.15,1.115);
  \node[blue!75!black,font=\small,anchor=west] at (3.20,0.86)
       {\(\boldsymbol B_{G}\!\parallel\!\boldsymbol E_{H}\)};

  \draw[red!70!black,very thick,->] (1.5,0.35) -- (0.79,1.89);
  \node[red!70!black,font=\small,anchor=south] at (0.62,2.06)
       {\(\boldsymbol B_{H}\!\parallel\!\boldsymbol E_{G}\)};

  \draw[gray!70] (1.772,0.476) -- (1.647,0.748) -- (1.375,0.622);

  \draw[black,very thick,->] (1.5,0.35) -- (2.44,2.65);
  \node[font=\small,anchor=south west] at (2.40,2.62) {\(\boldsymbol B\)};
  \draw[gray!60,dashed] (3.15,1.115) -- (2.44,2.65);
  \draw[gray!60,dashed] (0.79,1.89) -- (2.44,2.65);

  \draw[green!40!black,very thick,->] (1.5,0.35) -- (2.159,1.310);
  \node[green!40!black,font=\small,anchor=south west] at (2.10,1.30) {\(\boldsymbol E\)};

  \node[font=\small,align=left,anchor=north west] at (-0.15,-0.35)
    {(b) tangent plane at fixed \(r\):
     \(p_{G}p_{H}=-r^{2}\)};
\end{scope}

\end{tikzpicture}
\caption{Physical interpretation of the stationary cylindrical principal pair.
(a) The driven annular rope before axial compactification.  The blue and red helices indicate the magnetic directions contributed by the two rank-two sectors \(G\) and \(H\), respectively; they are not separate material flux tubes. The azimuthal electromotive period and the axial electric drive are maintained externally; after the identification of \S\ref{sec:compactification}, \(L_{\chi}k_{2}\) becomes the axial loop electromotive period. 
The resulting cross-sector coupling permits
\(\boldsymbol E\boldsymbol{\cdot}\boldsymbol B\neq0\).
(b) Local tangent-plane interpretation of the metric-conjugate pair.
Each sector is rank two, so \(\boldsymbol E_I\boldsymbol{\cdot}\boldsymbol B_I=0\), but \(\boldsymbol E\cdot\boldsymbol B
       =hr\bigl(|\boldsymbol B_{G}|^{2}-|\boldsymbol E_{G}|^{2}\bigr)\). 
The non-zero invariant of the completed field is produced by the crossed
pairings between the two sectors.}
\label{fig:decomposition-schematic}
\end{figure}
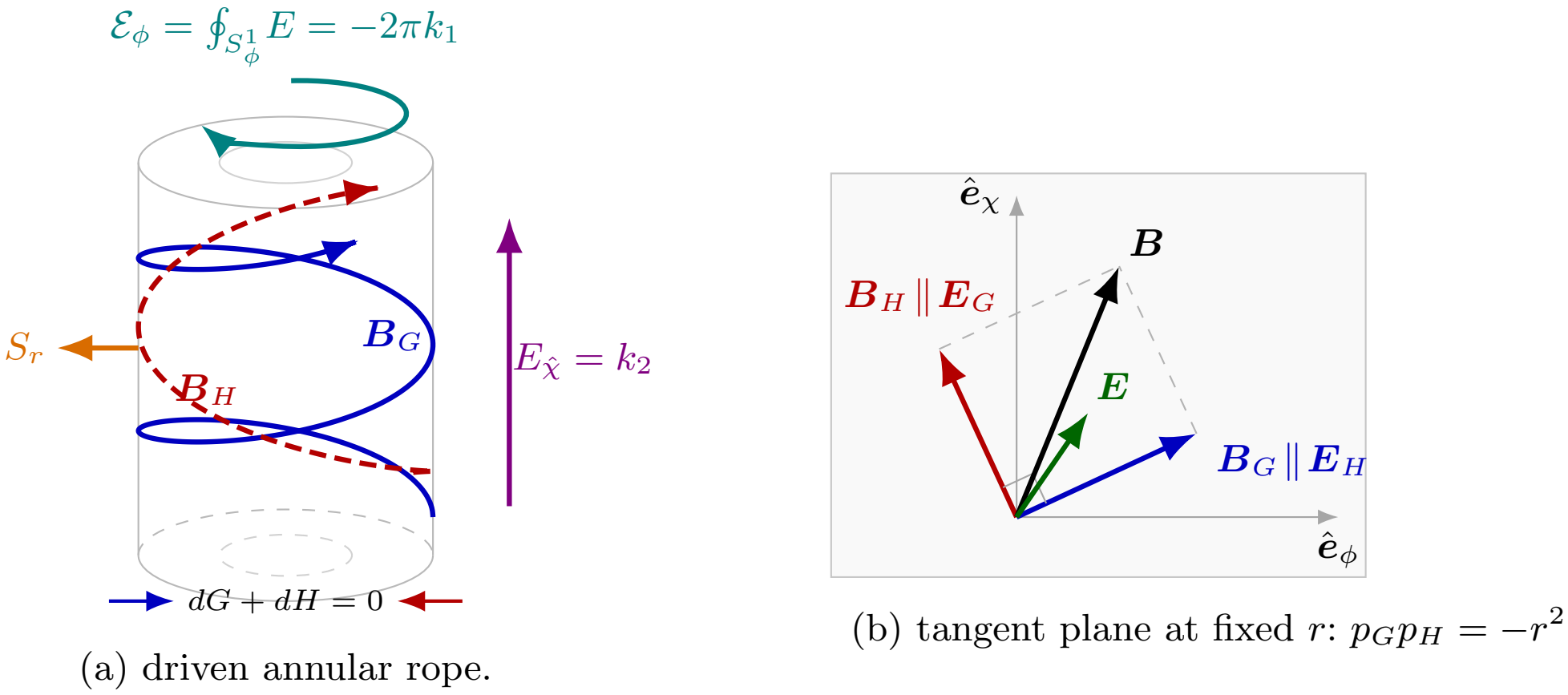

\medskip \noindent\textit{The total fields.} ---
We use the static observer \(u=\partial_{t}\) and the orthonormal spatial basis
\(\hat{\boldsymbol e}_{r}=\partial_{r}\),
\(\hat{\boldsymbol e}_{\phi}=r^{-1}\partial_{\phi}\),
\(\hat{\boldsymbol e}_{\chi}=\partial_{\chi}\).  Imposing the locking
relation~\eqref{eq:C-from-A-B}, the total electric and magnetic fields of the completed
configuration are
\begin{equation}
        \boxed{
        \boldsymbol E
        =
        -\frac{k_{1}}{r}\,
        \hat{\boldsymbol e}_{\phi}
        +
        k_{2}\,
        \hat{\boldsymbol e}_{\chi},
     \qquad
        \boldsymbol B
        =
        -
        B\left( a+ \kappa \right)
        \hat{\boldsymbol e}_{\phi}
        +\frac{B}{r}
        \left(1-r^2 a \kappa \right)
        \hat{\boldsymbol e}_{\chi},
        }
        \label{eq:total-B-static}
\end{equation}
where
\begin{equation}
\kappa(r):=h(r)C(r)
\label{eq:magnetic-mixing-profile}
\end{equation}
is the magnetic participation of the conjugate sector, discussed below.  Both fields are
tangent to the cylinders \(r=\mathrm{const.}\), which is what allows the entire decomposition
to be drawn in a single plane, as in Fig.~\ref{fig:decomposition-schematic}(b).  The electric field is remarkably simple: it is fixed entirely by the two constants of Proposition~\ref{prop:stationary-locking} and carries no radial component.

For later use we name the two observable magnetic components
\begin{equation}
        \mathcal B_{\phi}
        :=-B ( a + \kappa ),
        \qquad
        \mathcal B_{\chi}
        :=\frac{B}r\left(1 - r^2 a \kappa \right),
        \label{eq:total-magnetic-components}
\end{equation}
in terms of which the completed two-form takes the compact form
\begin{equation}
        \boxed{
        F
        =
        -k_1\,dt\wedge d\phi
        +
        k_2\,dt\wedge d\chi
        +
        r\mathcal B_{\chi}(r)\,
        dr\wedge d\phi
        -
        \mathcal B_{\phi}(r)\,
        dr\wedge d\chi.
        }
        \label{eq:F-stationary-compact-form}
\end{equation}
Written this way, \(dF=0\) is manifest: every coefficient depends on \(r\) alone and every
term already contains \(dr\) or is constant.  Equation~\eqref{eq:F-stationary-compact-form}
is the form used in the periodic-identification analysis of \S\ref{sec:compactification}.

\medskip \noindent\textit{How the two sectors contribute.} ---
The observable fields~\eqref{eq:total-B-static} are the sum of contributions from the two
principal sectors.  From Eq.~\eqref{eq:G-stationary-sector},
\begin{equation}
        \boldsymbol E_{G}
        = \frac{BC}{r}\left(
        \hat{\boldsymbol e}_{\phi}
        +
        ra\,
        \hat{\boldsymbol e}_{\chi} \right),
       \qquad
        \boldsymbol B_{G}
        =\frac{ B}{r}\left(
        -ra\,
        \hat{\boldsymbol e}_{\phi}
        +
        \hat{\boldsymbol e}_{\chi} \right),
        \label{eq:B-G-vector}
\end{equation}
and from Eq.~\eqref{eq:H-stationary-sector},
\begin{equation}
        \boldsymbol E_{H}
        = hB \left(
        -ra\,
        \hat{\boldsymbol e}_{\phi}
        +
        \,
        \hat{\boldsymbol e}_{\chi} \right),
      \qquad
     \boldsymbol B_{H}
        = -\kappa B\left(
        \hat{\boldsymbol e}_{\phi}
        		+ ra\,\hat{\boldsymbol e}_{\chi} \right).
        \label{eq:B-H-vector}
\end{equation}
These are decomposition-selected contributions; only their sum is the physical Maxwell field.

The magnetic participation \(\kappa=hC\) controls how much of the observable magnetic field
the conjugate sector carries.  When \(\kappa=0\) the sector \(H\) need not vanish, but it is
purely electric with respect to the static observer; the branch with two nonvanishing
magnetic helices is characterized by \(\kappa\neq0\).

Each sector is separately rank two, 
$ \boldsymbol E_{G}\cdot\boldsymbol B_{G}=0 $,  
$\boldsymbol E_{H}\cdot\boldsymbol B_{H}=0$,
and the two exchange their electric and magnetic directions,
\begin{equation}
        \boldsymbol E_{H}
        =
        hr\,\boldsymbol B_{G},
        \qquad
        \boldsymbol B_{H}
        =
        -hr\,\boldsymbol E_{G}
    \qarrow
    \boxed{~~
        \boldsymbol E_{H}
        \parallel
        \boldsymbol B_{G},
        \qquad
        \boldsymbol B_{H}
        \parallel
        \boldsymbol E_{G},~~}
        \label{eq:sector-parallel-directions}
\end{equation}
which is the spatial form of the Hodge-dual relation~\eqref{H:G}, which is schematically plotted in Fig.~\ref{fig:decomposition-schematic}.

\medskip \noindent\textit{The two helical directions.} ---
Define the pitch of any vector field tangent to the cylinders by
\begin{equation}
        p_{V}(r)
        :=
        r\frac{V_{\hat\chi}}{V_{\hat\phi}} .
        \label{eq:local-helical-pitch}
\end{equation}
For the two principal magnetic directions,
\begin{equation}
        p_{G}
        =
        r\frac{B_{G\hat\chi}}{B_{G\hat\phi}}
        =
        -\frac{B}{A}
        =
        -\frac{1}{a}, \qquad
        p_{H}
        =
        r\frac{B_{H\hat\chi}}{B_{H\hat\phi}}
        =
        \frac{r^{2}A}{B}
        =
        r^{2}a,
        \label{eq:H-sector-pitch}
\end{equation}
whose product is fixed entirely by the cylindrical metric,
\begin{equation}
        \boxed{
        p_{G}(r)\,p_{H}(r)=-r^{2}.
        }
        \label{eq:principal-pitch-product}
\end{equation}
As illustrated in Fig.~\ref{fig:decomposition-schematic}(b), the two sector magnetic fields are perpendicular within the tangent plane of each cylinder.  Their helices therefore wind oppositely and satisfy \(p_Gp_H=-r^2\), with a shallow helix paired with a steep one.  This metric relation is independent of Maxwell locking, which instead enforces \(dG+dH=0\).

\medskip \noindent\textit{Rank four from two rank-two pieces.} ---
Although \(G\) and \(H\) are each rank two and satisfy
\(\boldsymbol E_I\cdot\boldsymbol B_I=0\), their sum is generically
rank four.  
The mixed invariant,
\begin{equation}
        \boldsymbol E\cdot\boldsymbol B
        =
        \frac{h(1-C^{2})}{r}
        \left(
        B^{2}+r^{2}A^{2}
        \right)
        =
        hr\left(
        |\boldsymbol B_{G}|^{2}-|\boldsymbol E_{G}|^{2}
        \right),
        \label{eq:E-dot-B-helicity-conservation}
\end{equation}
is generically nonzero.
The second form makes the mechanism transparent: 
since the sector-diagonal products \(\boldsymbol E_I\cdot\boldsymbol B_I\) vanish, the only surviving terms are the cross-sector pairings,
\(\boldsymbol E_{G}\cdot\boldsymbol B_{H}+\boldsymbol E_{H}\cdot\boldsymbol B_{G}\).  The
parallel electric field of a non-ideal rope is therefore generated entirely by the coupling
between the two orthogonal contributions, and vanishes if either one is absent.  On a region satisfying Eq.~\eqref{eq:C-subluminal}, the completed field is nondegenerate precisely when
\(h\neq0\), that is, when \(k_{2}+k_{1}a\neq0\) in terms of the locking
data~\eqref{eq:C-from-A-B}.

\medskip \noindent\textit{The electric current.} ---
The homogeneous Maxwell equation \(dF=0\) imposes the stationary locking relation between the two principal sectors, while the inhomogeneous equation determines the physical electric current.
From \(d\star F=J_{\rm e}\),
\begin{equation}
        \boxed{
        \boldsymbol j_{\mathrm e}
        =
        -\mathcal B_{\chi}'\,
        \hat{\boldsymbol e}_{\phi}
        +
        \frac{1}{r}
        \left(
        r\mathcal B_{\phi}
        \right)'
        \hat{\boldsymbol e}_{\chi},
        }
        \label{eq:total-electric-current-vector}
\end{equation}
so radial gradients of the observable magnetic components are supported by azimuthal and
axial currents, generically helical.  The completed configuration is thus a current-carrying
electromagnetic rope, not a vacuum field; imposing the vacuum condition \(d\star F=0\) in
addition would leave only the uniform axial and cylindrical \(1/r\) branches.  This is also
why the phrase ``source free'' is avoided throughout: the completion is closed,
\(dF=0\), but it is emphatically not current free.

Finally, a current-carrying rank-four completion can be neither force-free nor ideal, which
sharply separates the present configurations from the force-free electrodynamics of
Refs.~\citep{Uchida1997,GrallaJacobson2014,GrallaIqbal2019}.  Since
\(F\wedge F\neq0\), the matrix \(F_{\mu\nu}\) is invertible, so
\begin{equation}
        F_{\mu\nu}J^{\nu}=0
        \quad\Longrightarrow\quad
        J^{\mu}=0,
\end{equation}
and for the same reason the ideal-MHD condition \(F_{\mu\nu}u^{\nu}=0\) admits no nonzero
timelike solution.  The generic two-sector rope must therefore be interpreted as a non-ideal, matter-supported and externally driven structure.

\subsection{Global support and boundary data}
\label{subsec:global-support}

The two constants of the locking relation encode externally maintained electric drives.
Because \(\phi\) is already periodic on the annulus, \(k_{1}\) fixes the azimuthal
electromotive period.  Before axial compactification, \(k_{2}\) is instead a uniform axial
electric drive, which may be maintained by end electrodes.  Once the identification
\(\chi\sim\chi+L_{\chi}\) is imposed in \S\ref{sec:compactification}, it also defines the
axial loop electromotive period.  Thus, on the periodic annulus and with
\(E=-k_{1}\,d\phi+k_{2}\,d\chi\),
\be{E:kk}
        \oint_{S^1_{\phi}} E=-2\pi k_{1},
        \qquad
        \oint_{S^1_{\chi}} E=L_{\chi}k_{2}.
\ee
Through Eq.~\eqref{eq:C-from-A-B}, these electric-drive data fix the complementary
amplitude \(hB\) and the radial mixing \(BC\) pointwise.  The nondegenerate two-helix branch
is therefore globally supported by nonzero electric drives, which must be maintained by
boundary conditions or external driving.

This has an immediate consequence for the admissible domain.  Regularity on the cylindrical
axis removes the azimuthal \(1/r\) electric component, \(k_{1}=0\), while localization at
radial infinity removes the uniform axial component, \(k_{2}=0\).  Imposing both, for
\(B\neq0\), reduces the locking relations to \(h=C=0\).  A nondegenerate stationary
completion must therefore live on a finite or annular radial domain and be maintained by
nontrivial electric drives; it cannot be a globally regular, isolated, self-contained
object.

Although \(\boldsymbol E\cdot\boldsymbol B\neq0\) on this branch, this does not by itself
imply helicity decay.  The corresponding global balance, on the periodic annulus and for
this stationary solution, is derived in
\S\ref{subsec:stationary-helicity-conservation}.

\subsection{Plasma support and stationary force--energy balance}
\label{subsec:plasma-support}

The construction so far fixes the electromagnetic field and the Amp\`ere current it carries.
It does not specify the material medium.  This subsection records the force and energy
balance that a stationary plasma realization must satisfy, and it rests on assumptions that
are listed here rather than left implicit.

\medskip
\noindent\emph{Assumptions of this subsection.}
(i) The state is stationary.
(ii) Bulk inertia is negligible, so the momentum balance reduces to a static force balance.
(iii) The plasma pressure is isotropic, \(p=p(r)\).
(iv) The domain is annular, excluding the cylindrical axis.
The purpose is not to select a unique material model but to identify the matter support
that the completed field requires; more general realizations are discussed at the end of the
subsection.

\medskip
On the annular domain the electric field~\eqref{eq:total-B-static} is divergence free,
\(\rho_{\mathrm e}=\boldsymbol\nabla\cdot\boldsymbol E=0\), and the current
density~\eqref{eq:total-electric-current-vector} gives a purely radial electromagnetic force
density:
\begin{align}
        \left(
        \rho_{\mathrm e}\boldsymbol E
        +
        \boldsymbol j_{\mathrm e}\times\boldsymbol B
        \right)_{r}
        &=
        -\mathcal B_{\chi}\mathcal B_{\chi}'
        -
        \frac{\mathcal B_{\phi}}{r}
        \left(
        r\mathcal B_{\phi}
        \right)'
        \nonumber\\
        &=
        -\frac{1}{2}
        \frac{d}{dr}
        \left(
        \mathcal B_{\phi}^{2}
        +
        \mathcal B_{\chi}^{2}
        \right)
        -
        \frac{\mathcal B_{\phi}^{2}}{r}.
        \label{eq:radial-lorentz-force}
\end{align}
The first term is the radial magnetic-pressure force and the second the curvature force
associated with the azimuthal component---the familiar screw-pinch combination.

Under assumptions (i)--(iv), the radial momentum balance
\(0=-\boldsymbol\nabla p+\rho_{\mathrm e}\boldsymbol E
+\boldsymbol j_{\mathrm e}\times\boldsymbol B\) reduces to
\begin{equation}
        \frac{dp}{dr}
        =
        -\frac{1}{2}
        \frac{d}{dr}
        \left(
        \mathcal B_{\phi}^{2}
        +
        \mathcal B_{\chi}^{2}
        \right)
        -
        \frac{\mathcal B_{\phi}^{2}}{r},
        \label{eq:stationary-pressure-balance}
\end{equation}
so that the pressure profile is fixed, up to a boundary value, by
\begin{equation}
\begin{split}
        p(r)
        ={}&
        p(r_{0})
        -
        \frac{1}{2}
        \left[
        \mathcal B_{\phi}^{2}(r)
        +
        \mathcal B_{\chi}^{2}(r)
        -
        \mathcal B_{\phi}^{2}(r_{0})
        -
        \mathcal B_{\chi}^{2}(r_{0})
        \right]
        -
        \int_{r_{0}}^{r}
        \frac{\mathcal B_{\phi}^{2}(s)}{s}\,ds .
        \label{eq:stationary-pressure-profile}
\end{split}
\end{equation}
An admissible isotropic support requires this pressure to remain finite and non-negative
throughout the chosen radial domain.  Equation~\eqref{eq:stationary-pressure-balance}
supplies \emph{one} admissible support model, not a unique plasma closure: realizations with
bulk inertia, pressure anisotropy, viscous stresses, or a solid mechanical support satisfy a
different balance, and the corresponding terms must then be added.

\medskip \noindent\textit{The required parallel non-ideal response.} ---
Write a generalized Ohm law schematically as
\(\boldsymbol E+\boldsymbol v\times\boldsymbol B=\boldsymbol{\mathcal R}_{\mathrm{ni}}\),
where \(\boldsymbol{\mathcal R}_{\mathrm{ni}}\) collects all non-ideal contributions.
Projecting along \(\boldsymbol B\) gives
\(\boldsymbol{\mathcal R}_{\mathrm{ni}}\cdot\boldsymbol B
=\boldsymbol E\cdot\boldsymbol B\).  Since
\(\boldsymbol E\cdot\boldsymbol B\neq0\) on the nondegenerate branch, the supporting medium
\emph{must} possess a nonzero non-ideal response parallel to the magnetic field.  Neither a
bulk drift nor a Hall term can supply it, because both
\((\boldsymbol v\times\boldsymbol B)\cdot\boldsymbol B\) and
\((\boldsymbol j_{\mathrm e}\times\boldsymbol B)\cdot\boldsymbol B\) vanish identically.

The reconstructed electromagnetic field fixes the required parallel response but does not select among the physical mechanisms that can provide it.  
Finite resistivity is the simplest local mechanism and is realized explicitly in \S\ref{subsec:resistive-electromagnet}; electron inertia and a nongyrotropic pressure tensor are possible alternatives.
The externally imposed electromotive drive does not replace these local terms: it maintains the electric field and supplies the power required by the stationary state.

\medskip \noindent\textit{Energy balance.} ---
The radial Poynting flux of the configuration is
\begin{equation}
        S_{r}
        =
        \frac{C\left(B^{2}+r^{2}A^{2}\right)}{r^{2}}
        \left(1+h^{2}r^{2}\right),
        \label{eq:stationary-branch-Poynting}
\end{equation}
which is nonzero whenever \(C\neq0\), and hence on the whole two-helix branch
\(\kappa=hC\neq0\).  On the nontrivial \(h\neq0\) branch, the zero-flux limit \(C=0\) forces
\(\boldsymbol B_{H}=0\), \(dG=-dH=0\) and \(r^{2}a=\text{constant}\), so the structure
degenerates to a pair of closed sectors.  Because the field is stationary, Poynting's
theorem reads
\begin{equation}
        \boxed{
        \frac{1}{r}
        \frac{d}{dr}
        \left(
        rS_{r}
        \right)
        =
        -\boldsymbol j_{\mathrm e}\cdot\boldsymbol E
       =
       - \frac{k_{1}}{r}\mathcal B_{\chi}'
        -
        \frac{k_{2}}{r}
        \left(
        r\mathcal B_{\phi}
        \right)'.
        }
        \label{eq:stationary-poynting-balance}
\end{equation}
It should be stated explicitly that \emph{stationary does not mean energetically isolated}.
Equation~\eqref{eq:stationary-poynting-balance} says that the radial variation of the
Poynting flux is balanced by electromagnetic work done on the current-carrying medium; a
strictly stationary state therefore requires that power input to be removed again by
matter-energy transport, radiation, heat conduction, or work at the radial boundaries.  
The same two constants \(k_{1}\) and \(k_{2}\) that fix the locking also control the global energy supply to the rope.
The electromagnetic geometry fixes the required current, radial force, parallel non-ideal response and power transfer, while their material realization depends on the chosen constitutive model.

\subsection{Driven Ohmic realization and force support}
\label{subsec:resistive-electromagnet}

The same Maxwell field admits a simple Ohmic benchmark.  Its purpose is narrow: it shows
that the geometrically reconstructed field can be carried by a familiar helical current
system.  The scalar Ohm law fixes the current, magnetic profile and Joule dissipation, but
does not by itself specify how the radial Lorentz force is supported.  Two alternative
force-support choices will be distinguished below: mechanical stress in a resistive
conductor and isotropic pressure balance in a plasma.  The explicit constant-\(\sigma\) example of
\S\ref{subsec:explicit-driven-solution} adopts the latter force support.  The two
interpretations share the same \((\boldsymbol E,\boldsymbol B,\boldsymbol j_{e})\) and differ
only in the material stress that balances the radial force.

\medskip
\noindent\emph{Assumptions of this subsection.}
The conducting medium is at rest, obeys a scalar Ohm law with \(\sigma(r)>0\), and is driven
by an external circuit; the Ohmic heat is removed so that the material state is stationary.
For the conductor interpretation, the Lorentz force is carried by mechanical support rather
than fluid pressure.  Stationary fields generated by helical conductors and homogenised
helical current sheets are standard in magnet theory, and their profiles, Lorentz forces and
structural support have been studied analytically and
numerically~\citep{Tominaka2001,Cain1983,Queval2015}.

\medskip
With \(\boldsymbol j_{e}=\sigma(r)\boldsymbol E\), the total field~\eqref{eq:total-B-static}
gives
\be{j:component}
  j_{\phi}= -\frac{\sigma k_{1}}{r}, \qquad  j_{\chi}= \sigma k_{2},
\ee
and the bulk charge density vanishes,
\(\rho_{e}=\boldsymbol\nabla\cdot\boldsymbol E=0\), although surface charges and the external
circuit are generally required at the conductor boundaries.  The two constants $ k_1$ and $k_2$ have a direct circuit interpretation as done in \S\ref{subsec:global-support}. 

Comparing Eq.~\eqref{j:component} with Eq.~\eqref{eq:total-electric-current-vector} gives 
$  \mathcal B_{\chi}'=\sigma(r)k_{1}/r$ and 
$ \bigl(r\mathcal B_{\phi}\bigr)'=\sigma(r)k_{2}r,$
so a prescribed conductivity yields an explicit magnetic profile.  For constant \(\sigma\),
\begin{equation}
        \mathcal B_{\chi}(r)
        =
        \mathcal B_{\chi 0}
        +
        \sigma k_{1}
        \ln\left(\frac{r}{r_{0}}\right),
        \qquad
        \mathcal B_{\phi}(r)
        =
        \frac{\sigma k_{2}}{2}\,r
        +
        \frac{I_{0}}{r},
        \label{eq:electromagnet-explicit-profile}
\end{equation}
where \(\mathcal B_{\chi 0}\) is a background axial field and \(I_{0}/r\) represents a
current enclosed inside the inner boundary.  The logarithmic term is regular on the annulus
\(r_{\mathrm{in}}\leq r\leq r_{\mathrm{out}}\), and shows again why an axis-excluding
geometry is natural when \(k_{1}\neq0\).

\medskip \noindent\textit{Inverting the locking map.} ---
These magnetic profiles can be matched to the principal-sector variables through the
stationary locking relations.  At each fixed radius define
\(\mathcal K_{1}:=hr^{2}A-BC\) and \(\mathcal K_{2}:=hB+AC\); closure imposes
\(\mathcal K_{1}=k_{1}\) and \(\mathcal K_{2}=k_{2}\).  The pointwise algebraic map
\((A,B,C,h)\mapsto(\mathcal B_{\phi},\mathcal B_{\chi},\mathcal K_{1},\mathcal K_{2})\)
has Jacobian
\begin{equation}
\det
\frac{\partial
\left(
\mathcal B_{\phi},
\mathcal B_{\chi},
\mathcal K_{1},
\mathcal K_{2}
\right)}
{\partial(A,B,C,h)}
=
\frac{
(1-C^{2})
\left(B^{2}+r^{2}A^{2}\right)
\left(1+r^{2}h^{2}\right)}
{r},
\label{eq:locking-map-jacobian}
\end{equation}
which is nonzero on every regular Lorentzian branch, that is, wherever Eq.~\eqref{eq:C-subluminal} holds.  
By the implicit-function theorem the geometric data
\((A,B,C,h)\) can then be reconstructed, locally uniquely, from the observable data
\((\mathcal B_{\phi},\mathcal B_{\chi},k_{1},k_{2})\).  This is the sense in which the
principal decomposition is not merely a rewriting: the two electric-drive data and the two
magnetic components determine the entire principal-plane geometry.

\medskip \noindent\textit{Forces and power.} ---
The electromagnetic force density is purely radial,
\begin{align}
        f_{r}^{\mathrm{EM}}
        &=
        \bigl(\boldsymbol j_{e}\times\boldsymbol B\bigr)_{r}
        =  -\sigma
        \left(
        \frac{k_{1}}{r}\mathcal B_{\chi}
        +
        k_{2}\mathcal B_{\phi}
        \right).
        \label{eq:electromagnet-lorentz-force}
\end{align}
In the conductor realization this force is carried by the mechanical stress tensor of the
conductor and its support,
\(\nabla_{j}\tau_{\mathrm{mat}}^{\,ji}+f_{\mathrm{EM}}^{\,i}=0\).  In the plasma
realization the same force may instead be balanced by an isotropic pressure gradient through
Eq.~\eqref{eq:stationary-pressure-balance}; this is the choice made in the explicit solution
below.  More general realizations may involve anisotropic pressure or other material
stresses.

Combining Joule heating with Poynting's theorem gives
\[
\frac{1}{r}\frac{d}{dr}\bigl(rS_{r}\bigr)
        =
        -\,\boldsymbol j_{e}\cdot\boldsymbol E
        =
        -\,\sigma(r)
        \left(
        \frac{k_{1}^{2}}{r^{2}}
        +
        k_{2}^{2}
        \right)
        <0 ,
\]
which is strictly negative for \(\sigma>0\): the Ohmic medium is a local sink of electromagnetic energy, the external circuit supplies the power, and heat removal maintains the stationary state.  
The field is externally driven and requires both a force-support mechanism and heat removal; it is not an isolated soliton.

\subsection{An explicit driven stationary solution}
\label{subsec:explicit-driven-solution}

To show that the reconstruction conditions are simultaneously realizable, rather than merely
formal pointwise constraints, we solve them explicitly for a constant-conductivity
configuration on the annulus \(1\leq r\leq2\).  Here the Ohm law fixes the magnetic profile
and dissipation, while the radial Lorentz force is assigned to isotropic pressure balance
rather than mechanical conductor support.  For \(\sigma=0.2\), \(k_{1}=0.1\),
\(k_{2}=0.2\), \(\mathcal B_{\chi0}=1\) and \(I_{0}=0.3\), the magnetic
components~\eqref{eq:electromagnet-explicit-profile} are regular, and the algebraic inverse
of \S\ref{subsec:resistive-electromagnet} selects a smooth branch throughout the annulus.
On that branch \(\max C^{2}\simeq0.0211<1\), so the Lorentzian signature condition holds
everywhere, while both pitch-shear diagnostics~\eqref{eq:shear-condition} remain
strictly nonzero.  With the boundary condition \(p(2)=0\), the radial force
balance~\eqref{eq:stationary-pressure-balance} yields a monotonically decreasing pressure
with \(0\leq p(r)\leq p(1)\simeq0.0235\).

\begin{figure}
    \centering
    \includegraphics[width=\textwidth]
    {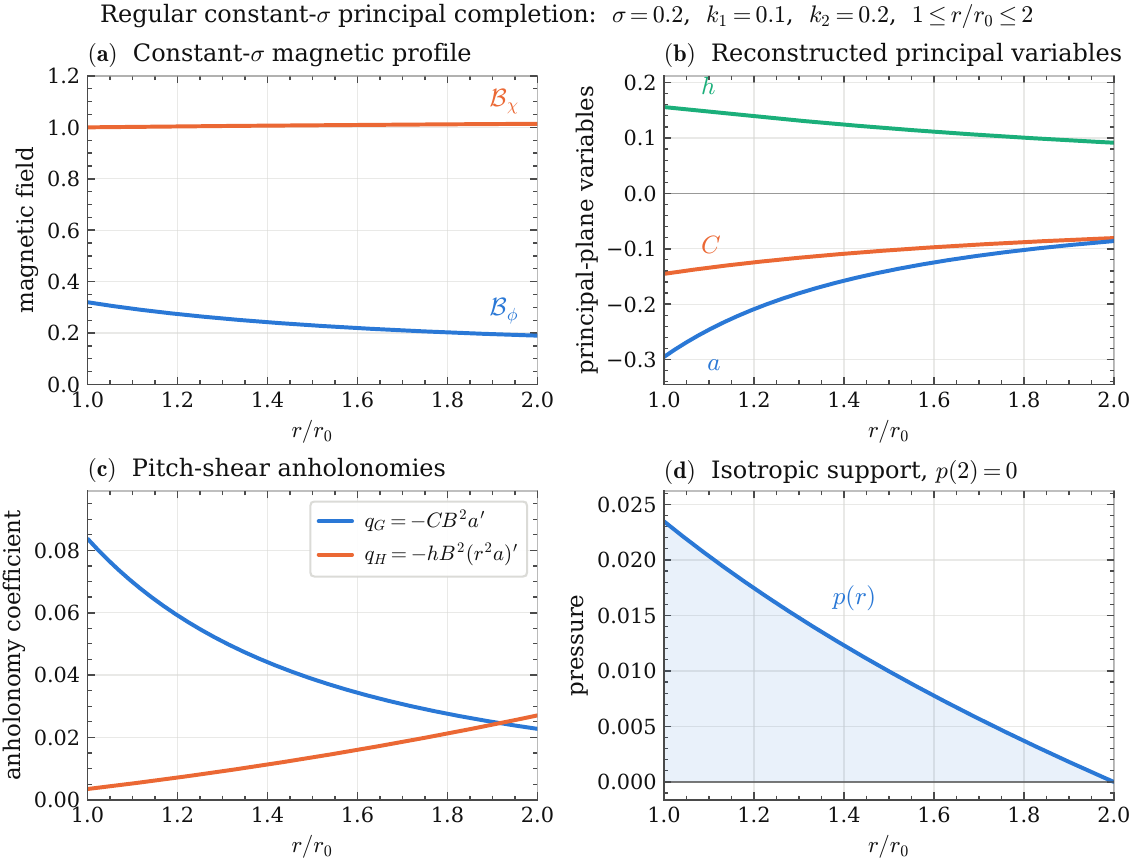}
    \caption{ Constant-$\sigma$ Ohmic profile with isotropic-pressure support: the regular constant-\(\sigma\) completion on
    \(1\leq r/r_{0}\leq2\), with \(\sigma=0.2\), \(k_{1}=0.1\) and \(k_{2}=0.2\).
    (a) The prescribed observable magnetic components \(\mathcal B_{\phi}\) and
    \(\mathcal B_{\chi}\)---this is the field a magnetic diagnostic would measure.
    (b) The principal-plane variables \(a\), \(C\) and \(h\) reconstructed from it by
    inverting the locking map: the pitch \(a\), the frame mixing \(C\), and the amplitude
    \(h\) of the complementary contribution.
    (c) The two pitch-shear (anholonomy) coefficients \(-CB^{2}a'\) and
    \(-hB^{2}(r^{2}a)'\).  Both are strictly nonzero across the annulus, so \emph{each}
    sector's winding direction shears with radius even though the total field is a Maxwell
    field.
    (d) The isotropic pressure profile with \(p(2)=0\); it is non-negative throughout, so the
    configuration can be held by a non-negative isotropic pressure profile.
    }
    \label{fig:constant-sigma-completion}
\end{figure}

Thus the closure locking of two individually sheared principal sectors is realized in an
explicit, regular, Lorentzian configuration supported by a non-negative isotropic pressure.
The full reconstruction and the numerical checks are given in
Appendix~\ref{app:constant-sigma-example} and summarized in
Fig.~\ref{fig:constant-sigma-completion}.

What this example does and does not establish deserves a sentence of its own.  It proves the
\emph{non-emptiness} of a smooth regular branch on a finite annulus: the constraints of
Proposition~\ref{prop:stationary-locking}, the signature bound~\eqref{eq:C-subluminal}, the
two shear conditions and non-negative pressure support can all hold at once.  It is not a
global existence result, and nothing here shows that an arbitrary prescribed magnetic
profile admits a regular principal completion.

\section{Periodic axial boundary condition and helical winding}
\label{sec:compactification}

\begin{quote}
\emph{Scope.} From this section onward we additionally identify \(\chi\sim\chi+L_\chi\), so that each fixed-radius surface becomes a two-torus. All preceding local results are independent of this boundary condition.
\end{quote}

\subsection{What the periodic identification does, and what it costs}
\label{subsec:what-periodicity-does}

Physically, \(\chi\sim\chi+L_\chi\) is the periodic-cylinder or
large-aspect-ratio surrogate for toroidal closure: a long plasma column whose two ends are joined, or equivalently a single periodic cell of an axially repeating system.  
Periodic domains underlie the classical relaxation and helicity
constructions~\citep{Woltjer1958,Taylor1974,Taylor1986,BevirGray1980,
Berger1997,XiaoPriorYeates2025}.
Related resistive relaxations of braided, line-tied fields demonstrate
how strongly the resulting topology depends on the boundary condition~\citep{YeatesHornigWilmotSmith2010,PontinWilmotSmithHornig2011}.
What it does \emph{not} do is include toroidal curvature: there is no major radius, no \(1/R\) field variation, and no Shafranov shift in the present model.  
It captures the topology of toroidal closure without its geometry.

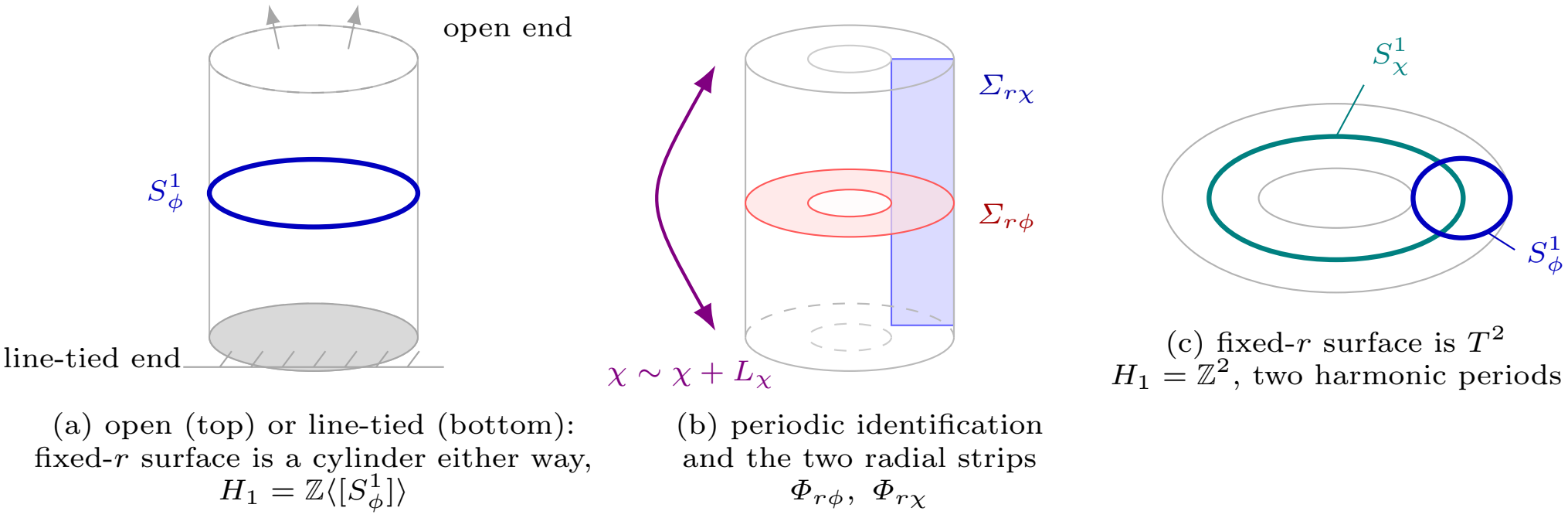
\begin{figure}
\centering
\begin{tikzpicture}[>=Latex,scale=0.85]

\begin{scope}[xshift=0cm]
  \def\Rx{1.05} \def\Ry{0.34} \def\Hh{2.8}
  \draw[gray!55] (0,\Hh) ellipse ({\Rx} and {\Ry});
  \draw[gray!55] (-\Rx,0) -- (-\Rx,\Hh);
  \draw[gray!55] ( \Rx,0) -- ( \Rx,\Hh);
  \draw[gray!55] (-\Rx,0) arc (180:360:{\Rx} and {\Ry});
  \draw[gray!55,dashed] (-\Rx,0) arc (180:0:{\Rx} and {\Ry});
  \draw[gray!70,dashed] (0,\Hh) ellipse ({\Rx} and {\Ry});
  \draw[gray!70,->] (-0.35,\Hh+0.10) -- (-0.45,\Hh+0.55);
  \draw[gray!70,->] ( 0.35,\Hh+0.10) -- ( 0.45,\Hh+0.55);
  \node[font=\scriptsize,anchor=west] at (\Rx+0.12,\Hh+0.30) {open end};
  \draw[gray!70,fill=gray!30] (-\Rx,0) arc (180:360:{\Rx} and {\Ry}) arc (0:180:{\Rx} and {\Ry});
  \foreach \k in {-0.9,-0.6,...,0.95}
     {\draw[gray!70] (\k*\Rx,-0.30) -- (\k*\Rx+0.12,-0.14);}
  \draw[gray!70] (-1.25*\Rx,-0.30) -- (1.25*\Rx,-0.30);
  \node[font=\scriptsize,anchor=east] at (-\Rx-0.14,-0.20) {line-tied end};
  \draw[blue!75!black,very thick,->] (0,1.45) ellipse ({\Rx} and {\Ry});
  \node[blue!75!black,font=\scriptsize,anchor=east] at (-\Rx-0.10,1.45) {\(S^{1}_{\phi}\)};
  \node[font=\scriptsize,align=center,anchor=north] at (0,-0.62)
    {(a) open (top) or line-tied (bottom):\\ fixed-\(r\) surface is a cylinder either way,\\
     \(H_{1}=\mathbb Z\langle[S^{1}_{\phi}]\rangle\)};
\end{scope}

\begin{scope}[xshift=5.4cm]
  \def\Rx{1.05} \def\Ry{0.34} \def\Hh{2.8}
  \fill[blue!14] (0.42,0.12) rectangle (\Rx,\Hh);
  \draw[blue!60] (0.42,0.12) rectangle (\Rx,\Hh);
  \draw[gray!55] (0,\Hh) ellipse ({\Rx} and {\Ry});
  \draw[gray!55] (-\Rx,0) -- (-\Rx,\Hh);
  \draw[gray!55] ( \Rx,0) -- ( \Rx,\Hh);
  \draw[gray!55] (-\Rx,0) arc (180:360:{\Rx} and {\Ry});
  \draw[gray!55,dashed] (-\Rx,0) arc (180:0:{\Rx} and {\Ry});
  \draw[gray!40] (0,\Hh) ellipse ({0.4*\Rx} and {0.4*\Ry});
  \draw[gray!40,dashed] (0,0) ellipse ({0.4*\Rx} and {0.4*\Ry});
  \draw[red!65,fill=red!12,fill opacity=0.65] (0,1.35) ellipse ({\Rx} and {\Ry});
  \draw[red!65,fill=white,fill opacity=0.9] (0,1.35) ellipse ({0.4*\Rx} and {0.4*\Ry});
  \node[red!65!black,font=\scriptsize,anchor=west] at (\Rx+0.10,1.20) {\(\Sigma_{r\phi}\)};
  \node[blue!65!black,font=\scriptsize,anchor=west] at (\Rx+0.10,2.50) {\(\Sigma_{r\chi}\)};
  \draw[violet,thick,<->] (-\Rx-0.30,0.06) .. controls (-\Rx-1.05,1.4) .. (-\Rx-0.30,\Hh-0.06);
  \node[violet,font=\scriptsize,anchor=north,align=center] at (-\Rx-0.55,-0.10)
       {\(\chi\sim\chi+L_{\chi}\)};
  \node[font=\scriptsize,align=center,anchor=north] at (0.1,-0.62)
    {(b) periodic identification\\ and the two radial strips\\
     \(\Phi_{r\phi} ,\ \Phi_{r\chi}\)};
\end{scope}

\begin{scope}[xshift=10.3cm,yshift=1.4cm]
  \draw[gray!60] (0,0) ellipse ({1.75} and {0.95});
  \draw[gray!60] (0,0) ellipse ({0.78} and {0.30});
  \draw[teal,very thick,->] (0,0) ellipse ({1.28} and {0.62});
  \draw[teal,thin] (0,0.62) -- (0.28,1.14);
  \node[teal,font=\scriptsize,anchor=south west] at (0.22,1.10) {\(S^{1}_{\chi}\)};
  \draw[blue!75!black,very thick,->] (1.265,0) ellipse ({0.49} and {0.40});
  \draw[blue!75!black,thin] (1.50,-0.33) -- (1.80,-0.52);
  \node[blue!75!black,font=\scriptsize,anchor=west] at (1.78,-0.58) {\(S^{1}_{\phi}\)};
  \node[font=\scriptsize,align=center,anchor=north] at (0,-1.15)
    {(c) fixed-\(r\) surface is \(T^{2}\)\\
     \(H_{1}=\mathbb Z^{2}\), two harmonic periods};
\end{scope}

\end{tikzpicture}
\caption{The topology of this section is introduced by a boundary condition, not by the
local decomposition.
(a) Two axial boundary conditions (schematic alternatives) that do \emph{not} produce the topology of this section.
(b) Imposing \(\chi\sim\chi+L_{\chi}\) closes the axial direction. 
(c) After the identification each fixed-radius surface is a two-torus with two independent cycles.  
}
\label{fig:domain-topology}
\end{figure}

The difference this makes is best stated as a comparison, illustrated in
Fig.~\ref{fig:domain-topology}.

\begin{itemize}
\item \emph{Before the identification} --- on an open or line-tied cylinder --- each surface
of fixed \(t\) and \(r\) is a cylinder.  Its first homology is generated by the single class
\([S^{1}_{\phi}]\).  A field line that is not closed simply runs out of the domain and
terminates on a boundary, and any helicity statement must be made relative to a reference
field with boundary transport terms accounted for~\citep{BergerField1984,FinnAntonsen1985}.
\item \emph{After the identification}, each fixed-radius surface is a genuine two-torus
\(T^{2}_{r}=S^{1}_{\phi}\times S^{1}_{\chi}\).  Three things become available at once: a
second noncontractible cycle, hence a rank-two first homology and a \emph{winding lattice}
\(H_{1}(T^{2}_{r},\mathbb Z)\simeq\mathbb Z^{2}\); two harmonic periods of the vector
potential, which is what forces the corrected helicity of \S\ref{sec:helicity}; and closed
field lines at resonant radii, which carry integral homology classes.
\end{itemize}

\noindent
The one-forms \(d\phi\) and \(d\chi\) are globally defined closed one-forms on \(T^{2}_{r}\),
although the angular functions \(\phi\) and \(\chi\) themselves need not be globally single
valued.  The completed field is the one obtained in \S\ref{sec:helical-fields},
Eqs.~\eqref{eq:total-B-static} and~\eqref{eq:F-stationary-compact-form}.

\subsection{Vanishing flux through fixed-radius tori and radial-strip fluxes}
\label{subsec:global-electric-holonomies}

The pullback of \(F\) to a fixed-\(t\), fixed-\(r\) torus vanishes,
\(F\big|_{T^{2}_{r}}=0\), because the completed field has no \(d\phi\wedge d\chi\)
component.  The magnetic fluxes through the two radial strips
$ \Sigma_{r\phi}= [r_{1},r_{2}]\times S^{1}_{\phi}$ and 
$  \Sigma_{r\chi}=[r_{1},r_{2}]\times S^{1}_{\chi}$ are
\begin{equation}
        \boxed{
        \Phi_{r\phi}
        =
        \int_{\Sigma_{r\phi}}F
        =
        2\pi
        \int_{r_{1}}^{r_{2}}
        r\mathcal B_{\chi}(r)\,dr,
  \qquad
        \Phi_{r\chi}
        =
        \int_{\Sigma_{r\chi}}F
        =
        -L_{\chi}
        \int_{r_{1}}^{r_{2}}
        \mathcal B_{\phi}(r)\,dr.
        }
        \label{eq:radial-chi-strip-flux}
\end{equation}
The sign in the second expression corresponds to the orientation \(dr\wedge d\chi\).  These
strips have boundaries at \(r_{1}\) and \(r_{2}\), so their fluxes are fixed by boundary data
and are \emph{not} topologically quantized.  In plasma terms, \(\Phi_{r\phi}\) is the axial
(``toroidal'') flux through the annular cross-section and \(\Phi_{r\chi}\) is the azimuthal
(``poloidal'') flux through a radial cut.

\subsection{Helical winding of the total magnetic field}
\label{subsec:total-magnetic-winding}

We treat the physically observable total field first, and only afterwards the winding
assigned to its two principal contributions; the two must not be conflated.

Because the total magnetic field has no radial component, its field lines remain on surfaces
of fixed \(r\).  For a tangent vector field
\(\boldsymbol V=V_{\hat\phi}\hat{\boldsymbol e}_{\phi}+V_{\hat\chi}\hat{\boldsymbol
e}_{\chi}\) on \(T^{2}_{r}\), with dimensional pitch~\eqref{eq:local-helical-pitch}, it is
convenient to use the dimensionless normalized pitch
\(\nu_{V}(r):=(2\pi/L_{\chi})\,p_{V}(r)\).  A field line closes after \(m\) turns around
\(S^{1}_{\phi}\) and \(n\) turns around \(S^{1}_{\chi}\) when
\begin{equation}
        \Delta\phi=2\pi m,
        \quad
        \Delta\chi=nL_{\chi},
     \qarrow
        p_{V}(r)
        =
        \frac{n}{m}\frac{L_{\chi}}{2\pi},
        \quad
        \nu_{V}(r)
        =
        \frac{n}{m}\in\mathbb Q,
        \label{eq:rational-winding-condition}
\end{equation}
and for a primitive closed curve one may take \(\gcd(m,n)=1\).  The closed field line then
represents the homology class~\citep{PriorMacTaggart2020}
\([\gamma]=m[S^{1}_{\phi}]+n[S^{1}_{\chi}]\in H_{1}(T^{2}_{r},\mathbb Z)\).

For the total magnetic field~\eqref{eq:total-B-static}, the pitch is
\begin{equation}
        p_{B}(r)
        =
        r\frac{\mathcal B_{\chi}}{\mathcal B_{\phi}}
        = -\frac{1-r^{2}a \kappa }{ a+ \kappa }
        ,
        \label{eq:total-magnetic-pitch}
\end{equation}
so a physical field line closes at a radius \(r=r_{\ast}\) when
\begin{equation}
        \boxed{
        -\frac{2\pi}{L_{\chi}}
        \frac{1
        -
       r_{\ast}^{2}a(r_{\ast}) \kappa(r_\ast)
        }{
        a(r_{\ast})
        +
        \kappa(r_{\ast})
        }
        =
        \frac{n}{m}.
        }
        \label{eq:total-magnetic-resonant-surface}
\end{equation}
These are the rational, or resonant, magnetic surfaces of the completed rope, and they are
the same objects familiar from tokamak and pinch theory.

It is worth being explicit about what Eq.~\eqref{eq:total-magnetic-resonant-surface} does
and does not do.  The pitch \(p_{B}(r)\) varies continuously with radius, and the radial
strip fluxes~\eqref{eq:radial-chi-strip-flux} vary continuously with the boundary data.  The
integers \((m,n)\) do not quantize either of them.  What the condition does is
\emph{select radii}: it picks out those surfaces on which a continuously varying helical
field line happens to close, and therefore defines an integral homology class.  Requiring a
prescribed rational winding of the total field restricts the allowed continuous loop-voltage
data through \(\kappa\), but selects no discrete values of the electric-field amplitude.  It
is a resonance condition, not a flux-quantization condition.

The special cases \(\mathcal B_{\chi}=0\) and \(\mathcal B_{\phi}=0\) describe purely
azimuthal and purely axial magnetic lines, and may be regarded as the limiting winding
classes \((m,n)=(1,0)\) and \((m,n)=(0,1)\).

\subsection{Winding assigned to the two principal contributions}
\label{subsec:principal-sector-winding}

The winding of the total field just described is a property of the measurable rope, and is
defined whenever \(\mathcal B_{\phi}\) and \(\mathcal B_{\chi}\) are; in particular it is
defined when \(\kappa=0\).  The winding of the \emph{conjugate contribution}, by contrast, is
a property of the decomposition and exists only on the two-helix branch \(\kappa\neq0\).  It
is a finer classification of the same physical field, not an additional  field.

The total magnetic field is the sum of the two sector contributions,
\(\boldsymbol B=\boldsymbol B_{G}+\boldsymbol B_{H}\), with components given in
Eqs.~\eqref{eq:B-G-vector} and~\eqref{eq:B-H-vector}.  Where \(A\neq0\), \(B\neq0\) and
\(\kappa\neq0\), both sector pitches are finite and obey
Eq.~\eqref{eq:principal-pitch-product}.  Their normalized pitches are
\begin{equation}
        \nu_{B_{G}}(r)
        =
        -\frac{2\pi}{L_{\chi}}
        \frac{1}{a(r)}, \qquad
        \nu_{B_{H}}(r)
        =
        \frac{2\pi}{L_{\chi}}r^{2}a(r),
        \label{eq:normalized-BH-pitch}
\end{equation}
and a sector line closes when
\begin{equation}
        \nu_{B_{G}}(r)
        =
        \frac{n_{G}}{m_{G}},
\quad
  \nu_{B_{H}}(r)
        =
        \frac{n_{H}}{m_{H}},
        \qquad
        m_{G}, n_{G}, m_{H}, n_{H} \in\mathbb Z,
        \label{eq:BG-rational-surface}
\end{equation}
the corresponding closed curves representing
\begin{equation}
        [\gamma_{G}]
        =
        m_{G}[S^{1}_{\phi}]
        +
        n_{G}[S^{1}_{\chi}],
   \qquad
        [\gamma_{H}]
        =
        m_{H}[S^{1}_{\phi}]
        +
        n_{H}[S^{1}_{\chi}].
        \label{eq:gammaH-homology}
\end{equation}

The two sector fields need not close at the same radius; simultaneous closure requires both
normalized pitches to be rational.  Using Eq.~\eqref{eq:principal-pitch-product}, their
product is
\begin{equation}
        \nu_{B_{G}}(r)\,
        \nu_{B_{H}}(r)
        =
        -\left(
        \frac{2\pi r}{L_{\chi}}
        \right)^{2},
        \label{eq:normalized-principal-pitch-product}
\end{equation}
so simultaneous rational winding imposes a further condition on the dimensionless radius \(2\pi r/L_{\chi}\).  
Whenever both sector magnetic fields are nonzero, their pitches have opposite signs and obey the orthogonality relation~\eqref{eq:principal-pitch-product}, while their non-closures cancel according to \(dG+dH=0\).  
These two facts are logically independent: the first is geometry of the cylinder, the second is Maxwell's equations.

\section{Magnetic helicity and winding pairings on the periodic annulus}
\label{sec:helicity}
\begin{quote}
\emph{Scope.} We now work on the periodic annulus \(V=[r_1,r_2]\times T^2\) introduced in \S\ref{sec:compactification}.
\end{quote}

\noindent
The stationary rope on the periodic annulus carries two related but distinct structures: a
continuous
magnetic-helicity functional determined by the radial trajectory of the accumulated magnetic
fluxes~\citep{Cantarella2000}, and the integer-valued intersection pairing of closed helical
winding classes on \(T^{2}_{r}\).  Both are governed by the same canonical antisymmetric
form.  The helicity realizes it on the continuous flux plane; the torus intersection number
realizes it on the integral winding lattice.  Their relation becomes explicit when the
sector fluxes are radially localized.

\subsection{Why the ordinary helicity integral is ambiguous here}
\label{subsec:canonical-helicity}

Let \(\mathscr B:=F|_{dt=0}\) denote the spatial magnetic two-form on a constant-time slice, and let \(\mathscr A\) be a spatial potential one-form satisfying
\(\mathscr B=d\mathscr A\).  On a simply connected domain, the magnetic helicity
\(\int\mathscr A\wedge\mathscr B\) is gauge invariant when the magnetic field is tangent to the boundary, because a gauge transformation
\(\mathscr A\to\mathscr A+d\lambda\) with single-valued \(\lambda\) leaves the integral unchanged.  
The domain $V$ is not simply connected, and this is where the problem
arises.  On \(V\) one may add to \(\mathscr A\) a \emph{closed but not exact} one-form,
\begin{equation}
        \mathscr A
        \longrightarrow
        \mathscr A
        +
        d\lambda
        +
        c_{\phi}\,d\phi
        +
        c_{\chi}\,d\chi,
        \label{eq:general-gauge-transformation}
\end{equation}
with constants \(c_{\phi},c_{\chi}\).  Such a shift leaves the magnetic field
\(\mathscr B=d\mathscr A\) completely unchanged---it is invisible to any measurement of
\(\boldsymbol B\)---yet it changes \(\int_{V}\mathscr A\wedge\mathscr B\).  The raw
Chern--Simons integral therefore depends on an arbitrary choice, namely the two loop periods of the vector potential around the noncontractible cycles, and it is not by itself a
property of the magnetic field.  Physically, the time derivatives of the two potential periods are fixed by the loop electromotive forces (Eq.~\eqref{E:kk}), so this ambiguity cannot be
dismissed as a gauge artefact of no consequence in a driven system.

The standard remedy is to add correction terms that cancel the ambiguity, giving the
\emph{generalized magnetic helicity} for multiply connected
domains~\citep{BevirGray1980,MacTaggartValli2019}.  We set this up now.  For the completed field, the magnetic two-form introduced above takes the explicit form
\begin{equation}
        \mathscr B
        :=
        F\big|_{dt=0}
        =
        X(r)\,dr\wedge d\phi
        +
        Y(r)\,dr\wedge d\chi,
        \label{eq:helicity-spatial-twoform}
\end{equation}
with \(X(r):=r\mathcal B_{\chi}=B(1-r^{2}a\kappa)\) and
\(Y(r):=-\mathcal B_{\phi}=B(a+\kappa)\).  
A compatible spatial potential may be chosen in the angular form
$  \mathscr A
        =
        \psi_{\phi}(r)\,d\phi
        +
        \psi_{\chi}(r)\,d\chi,$ with  $\psi_{\phi}'=X$ and $ \psi_{\chi}'=Y,$
the total magnetic fluxes through the two radial strips are
\begin{equation}
        \Phi_{r\phi}
        :=
        2\pi
        \int_{r_{1}}^{r_{2}}
        X(r)\,dr,
        \qquad
        \Phi_{r\chi}
        :=
        L_{\chi}
        \int_{r_{1}}^{r_{2}}
        Y(r)\,dr,
        \label{eq:total-strip-fluxes}
\end{equation}
and the two loop periods of the potential on the inner boundary are
\begin{equation}
        P_{\phi}
        :=
        \oint_{S^{1}_{\phi}(r_{1})}\mathscr A
        =
        2\pi\psi_{\phi}(r_{1}),
        \qquad
        P_{\chi}
        :=
        \oint_{S^{1}_{\chi}(r_{1})}\mathscr A
        =
        L_{\chi}\psi_{\chi}(r_{1}).
        \label{eq:inner-potential-periods}
\end{equation}
For \(V=[r_{1},r_{2}]\times T^{2}\), the two-cycle specialization of the generalized
Bevir--Gray helicity is
\begin{equation}
        \boxed{
        H_{M}
        := H_0 + P_{\phi}\Phi_{r\chi}-P_{\chi}\Phi_{r\phi};
        \qquad
        H_{0}
        :=
        \int_{V}
        \mathscr A\wedge\mathscr B.
        }
        \label{eq:canonical-helicity-definition}
\end{equation}
The first term is the usual Chern--Simons integral; the remaining two remove its dependence
on the loop periods.  We refer to \(H_{M}\) simply as the generalized magnetic helicity.

The invariance is immediate.  For the exact part of
Eq.~\eqref{eq:general-gauge-transformation},
\begin{equation}
        \Delta_{\lambda}H_{0}
        =
        \int_{V}d\lambda\wedge\mathscr B
        =\int_{\partial V}\lambda\,\mathscr B  - \int_{V}\lambda\,d\mathscr B
        =        0,
        \label{eq:exact-gauge-invariance}
\end{equation}
since \(d\mathscr B=0\) and the pullback of \(\mathscr B\) to each radial boundary torus
vanishes---every term in Eq.~\eqref{eq:helicity-spatial-twoform} contains \(dr\).  The
periods are unchanged because \(\lambda\) is single valued.  For the harmonic part,
\(\Delta_{\mathrm{harm}}H_{0}=-2\pi c_{\phi}\Phi_{r\chi}+L_{\chi}c_{\chi}\Phi_{r\phi}\),
while \(\Delta P_{\phi}=2\pi c_{\phi}\) and \(\Delta P_{\chi}=L_{\chi}c_{\chi}\), so that
\(\Delta(P_{\phi}\Phi_{r\chi}-P_{\chi}\Phi_{r\phi})
=2\pi c_{\phi}\Phi_{r\chi}-L_{\chi}c_{\chi}\Phi_{r\phi}\) cancels it exactly.  Hence $   \Delta H_{M}=0,$      
and \(H_{M}\) is the appropriate helicity functional for this geometry.

\subsection{Flux-plane area representation}
\label{subsec:helicity-flux-plane}

Choose the representative for which the potential periods vanish at the inner boundary,
\(\psi_{\phi}(r_{1})=\psi_{\chi}(r_{1})=0\); since \(H_{M}\) is invariant under changes of
harmonic representative, this does not affect its value.  Define the accumulated
radial-strip flux vector
\begin{equation}
        \vec{\Phi}(r)
        :=
        \left(
        \Phi_{r\phi}(r),
        \Phi_{r\chi}(r)
        \right)
        =
        \left(
        2\pi\int_{r_{1}}^{r}X(s)\,ds,
        L_{\chi}\int_{r_{1}}^{r}Y(s)\,ds
        \right).
        \label{eq:running-rchi-flux-helicity}
\end{equation}
Using \(d\vec{\Phi}=(2\pi X,\,L_{\chi}Y)\,dr\), the generalized helicity becomes
\begin{equation}
        \boxed{
        H_M
        =
        \int
        \left(
        \Phi_{r\chi}\,d\Phi_{r\phi}
        -
        \Phi_{r\phi}\,d\Phi_{r\chi}
        \right)
        =
        -\int
        \omega\left(\vec{\Phi},d\vec{\Phi}\right),
        }
        \label{eq:canonical-helicity-flux-area}
\end{equation}
with $  \omega(a,b)
        :=
        a_{\phi}b_{\chi}
        -
        a_{\chi}b_{\phi} .$
This is the cylindrical specialization of the familiar flux-coordinate representation of
helicity in toroidal domains~\citep{Boozer1986,MacTaggartValli2019}.

The two axes of the flux plane have a direct physical meaning, and it is worth naming it
before the picture is used.  The horizontal coordinate \(\Phi_{r\phi}(r)\) is the axial
magnetic flux accumulated between the inner boundary and radius \(r\); the vertical
coordinate \(\Phi_{r\chi}(r)\) is the azimuthal flux accumulated over the same interval.  
The \emph{direction} of \(\vec\Phi(r)\) therefore records the relative axial and azimuthal magnetic-flux content accumulated out to that radius---in effect, records the cumulative axial-to-azimuthal flux composition---and the \emph{turning} of that direction as \(r\) increases is what the helicity measures.

\begin{figure}
\centering
\includegraphics[width=\linewidth]{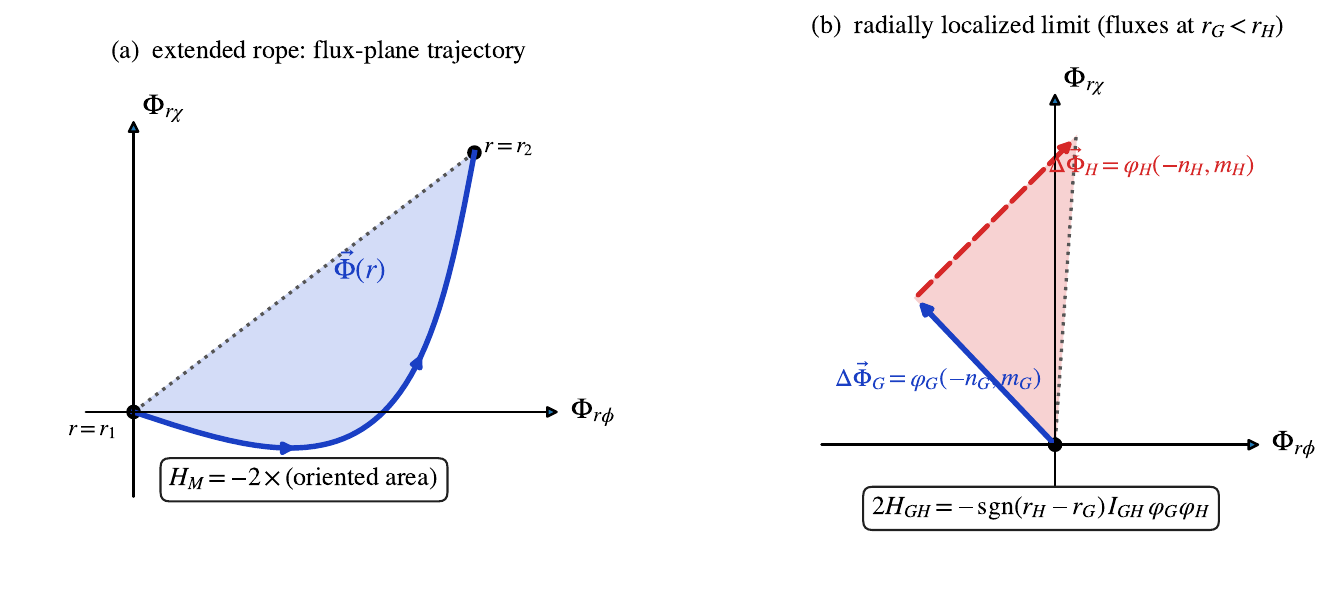}
\put (-235,40) {\tiny{(Azimuthal flux)}}
\put (-330,139) {\tiny{(axial flux)}}
\caption{Flux-plane representation of the generalized magnetic helicity.  The
axes are the accumulated axial and azimuthal fluxes.
(a) For an extended rope, \(H_M\) is minus twice the oriented area
enclosed by \(\vec\Phi(r)\) and its closing chord,
Eq.~\eqref{eq:canonical-helicity-flux-area}.
(b) In the formal localized-shell limit, two sector flux increments
form a triangle whose area gives
\(2H_{GH}=-\operatorname{sgn}(r_H-r_G)I_{GH}\varphi_G\varphi_H\).
This distributional limit illustrates the intersection pairing but is
not asserted to be a smooth equilibrium.}
\label{fig:fluxplane}
\end{figure}

As illustrated in Fig.~\ref{fig:fluxplane}(a), \(\vec\Phi(r)\) traces a curve in this plane
as \(r\) increases, and \(H_{M}\) is minus twice the oriented area enclosed by the curve and
the straight segment joining its endpoint to the origin.  A straight flux trajectory gives
\(H_{M}=0\): if the accumulated flux always points in the same direction, there is no helicity.  
The helicity vanishes when the flux direction is radially constant; when that direction varies, the flux amplitudes determine the weight of each contribution.

\subsection{Sector decomposition and radial ordering}
\label{subsec:helicity-sector-decomposition}
\label{subsec:radially-ordered-helicity}

The magnetic two-forms carried by the two principal sectors,
Eqs.~\eqref{eq:B-G-vector} and~\eqref{eq:B-H-vector}, are
\begin{equation}
        \mathscr B_{I}
        = X_I\,dr\wedge d\phi
        +
        Y_I\,dr\wedge d\chi,
        \label{eq:helicity-BH}
\end{equation}
with
\begin{equation}
       ( X_{G}, Y_G) =(B, A),
        \qquad
        (X_{H}, Y_H)= \kappa (-r^{2}A, B),
        \label{eq:sector-XY-H}
\end{equation}
and \(\mathscr B=\mathscr B_{G}+\mathscr B_{H}\).  The corresponding running flux vectors
\(\vec{\Phi}_{I}(r)=(\Phi^{I}_{r\phi}(r),\Phi^{I}_{r\chi}(r))\), \(I=G,H\), satisfy
\(\vec{\Phi}=\vec{\Phi}_{G}+\vec{\Phi}_{H}\) and the local increment
\begin{equation}
        d\Phi^{I}_{r\phi}
        =
        2\pi X_{I}\,dr,
        \qquad
        d\Phi^{I}_{r\chi}
        =
        L_{\chi}Y_{I}\,dr
        \label{eq:sector-flux-differentials}
\end{equation}
is dual to the winding direction.
Magnetic helicity is widely used as a global measure of magnetic-field organization and, in suitably closed systems, as a constraint on magnetic relaxation~\citep{Woltjer1958,Taylor1974,Taylor1986}.  
Its total value alone, however, does not identify which radial feature of a flux rope carries that helicity.  
The principal decomposition provides a profile-level diagnostic of this internal organization: as shown below, the sector-diagonal terms measure flux-weighted radial pitch shear within each principal magnetic direction, whereas the cross term measures the radially ordered coupling between the two directions.
Expanding Eq.~\eqref{eq:canonical-helicity-flux-area} gives an algebraic self--mutual split, analogous to the standard self--mutual decompositions of magnetic helicity~\citep{Moffatt1969,Cantarella2000,Candelaresi2021},
\begin{equation}
        \boxed{
        H_{M}
        =
        H_{GG}
        +
        H_{HH}
        +
        2H_{GH},
        }
        \label{eq:canonical-helicity-sector-split}
\end{equation}
with
\begin{equation}
        H_{II}
        :=
        -
        \int_{r_{1}}^{r_{2}}
        \omega
        \left(
        \vec{\Phi}_{I},
        d\vec{\Phi}_{I}
        \right),
        \quad
        2H_{GH}
        :=
        -
        \int_{r_{1}}^{r_{2}}
        \Big[
        \omega
        \left(
        \vec{\Phi}_{G},
        d\vec{\Phi}_{H}
        \right)
        +
        \omega
        \left(
        \vec{\Phi}_{H},
        d\vec{\Phi}_{G}
        \right)
        \Big].
\label{eq:sector-mutual-helicity}
\end{equation}
The three terms are not independent observables.  Only their sum \(H_M\) is the generalized helicity of the physical magnetic field; \(H_{GG}\), \(H_{HH}\) and \(H_{GH}\) are contributions selected by the principal decomposition and are no more separately measurable than the sector fields themselves.  Once the principal variables have been reconstructed from the observable magnetic profile and the applied electric drives, however, the split identifies whether the total helicity arises predominantly from radial pitch shear in either principal direction or from their mutual radial ordering.  It can therefore distinguish ropes having similar total helicity but different internal radial organization.  This is a geometrical diagnostic of the helicity budget, not by itself a criterion for stability, relaxation or transport.

Writing \(\vec{\Phi}(r)=\int_{r_{1}}^{r}d\vec{\Phi}(s)\) and substituting into
Eq.~\eqref{eq:canonical-helicity-flux-area} gives
\begin{equation}
        H_{M}
        =
        -
        \int_{r_{1}<s<r<r_{2}}
        \omega
        \left(
        d\vec{\Phi}(s),
        d\vec{\Phi}(r)
        \right)
        =
        -\frac{1}{2}
        \int_{r_{1}}^{r_{2}}
        \int_{r_{1}}^{r_{2}}
        \operatorname{sgn}(r-s)\,
        \omega
        \left(
        d\vec{\Phi}(s),
        d\vec{\Phi}(r)
        \right).
        \label{eq:double-ordered-helicity}
\end{equation}
Both \(\omega(d\vec\Phi(s),d\vec\Phi(r))\) and \(\operatorname{sgn}(r-s)\) are antisymmetric
under \(r\leftrightarrow s\), so their product is symmetric; this is how an antisymmetric
flux-plane pairing produces a symmetric mutual-helicity contribution.  The helicity therefore
measures not only the relative directions of the magnetic flux increments but also their
radial ordering---which flux family sits inside which.

\subsection{Sector self-helicity as integrated radial pitch shear}
\label{subsec:self-helicity-radial-shear}

The sector-diagonal contributions have a direct interpretation in terms of the radial shear
of the principal planes---the same shear that measures the local anholonomy in~\S\ref{subsec:anholonomy}.  With the radial ordering convention above,
\begin{equation}
    H_{II}
    =
    -\int_{r_1<s<r<r_2}
    \omega\!\left(
        d\boldsymbol{\Phi}_I(s),
        d\boldsymbol{\Phi}_I(r)
    \right).
    \label{eq:self-helicity-ordered}
\end{equation}
Introduce $   b_G(r) \equiv a(r),$ $ b_H(r) \equiv r^2a(r)$,
$ W_G(r) \equiv B(r),$ and $
    W_H(r) \equiv \kappa(r)B(r),$
where \(\kappa=hC\); the \(b_{I}\) are sector shear variables and the \(W_{I}\) are the corresponding flux weights.  The infinitesimal flux vectors are
$  d\boldsymbol{\Phi}_G(r)
    =
    W_G(r)
    \bigl(
        2\pi,
        L_\chi b_G(r)
    \bigr)\,dr $ and 
$   d\boldsymbol{\Phi}_H(r)
    =  W_H(r)
    \bigl(
        -2\pi b_H(r),
        L_\chi
    \bigr)\,dr ,$
so that the self-helicity becomes
\begin{equation}
    H_{II}
    =
    -2\pi L_\chi
    \int_{r_1<s<r<r_2}
    W_I(s)W_I(r)
    \bigl[
        b_I(r)-b_I(s)
    \bigr]\,ds\,dr .
    \label{eq:HGG-pitch-difference}
\end{equation}
Using $  b_I(r)-b_I(s)
    =
    \int_s^r b_I'(u)\,du$
and exchanging the order of integration gives the equivalent single-integral representation
\begin{equation}
    \boxed{
    H_{II}
    =
    -2\pi L_\chi
    \int_{r_1}^{r_2}
    b_I'(u)
    \left[
        \int_{r_1}^{u}W_I(s)\,ds
    \right]
    \left[
        \int_{u}^{r_2}W_I(r)\,dr
    \right]du .
    }
    \label{eq:HGG-integrated-shear}
\end{equation}
Thus \(H_{II}\) is a flux-weighted integral of the radial pitch shear \(b_I'(r)\).  If
\(W_I(r)\) has a fixed sign throughout the domain, then
  $  b_I'(r) \gtrless 0
    ~\Longrightarrow~
    H_{II} \lessgtr 0, $
and a radially constant pitch, \(b_I'(r)=0\), gives \(H_{II}=0\).

The same shear appears in the local anholonomy diagnostic~\eqref{eq:shear-condition}.
Setting \(C_G(r)=C(r)\) and \(C_H(r)=h(r)\), Eq.~\eqref{eq:HGG-integrated-shear} may be
written as
\begin{equation}
    H_{II}
    =
    2\pi L_\chi
    \int_{r_1}^{r_2}
    \frac{q_I(u)}{C_I(u)B^2(u)}
    \left[
        \int_{r_1}^{u}W_I(s)\,ds
    \right]
    \left[
        \int_{u}^{r_2}W_I(r)\,dr
    \right]du .
    \label{eq:HGG-anholonomy}
\end{equation}
Equation~\eqref{eq:HGG-anholonomy} establishes the direct relation between local
principal-sector shear and global sector self-helicity, for $C_I\neq 0$.
On the regular two-helix branch, the same pitch controls both $q_I$ and $H_{II}$. 

In plasma language, the sector self-helicity measures how much the winding direction of that sector's flux turns between the inner and the outer boundary, weighted by how much flux sits at each radius.  
It is \emph{not} the framed self-linking of an individual thin flux tube: no framing is involved, and no thin tube is being linked with itself.  
Nonzero self-helicity requires shear somewhere, but a non-monotonic shear profile can produce cancellations, so vanishing total self-helicity does not imply vanishing local shear.

\medskip \noindent\textit{Integrable sectors and global contributions.}---
In the absence of global topological obstructions, a closed rank-two
sector admitting global Euler potentials has vanishing standard
self-helicity.  
On the regular two-helix branch \(C h\neq0\), the radial shear entering \(H_{II}\) also controls the local anholonomy \(q_I\); hence nonzero sector-diagonal self-helicity implies sector-plane anholonomy somewhere in the annulus.
This implication does not extend to integrable limits such as \(C=0\),
where a closed sector may retain a global helicity contribution if
single-valued Euler potentials are topologically obstructed.  
Conversely, even on the two-helix branch, nonzero local anholonomy may integrate to zero through radial cancellation.

\medskip \noindent\textit{The constant-\(\sigma\) solution.}---
For the driven stationary solution of \S\ref{subsec:explicit-driven-solution} and
Appendix~\ref{app:constant-sigma-example}, take \(L_\chi=2\pi\).  The reconstructed pitch satisfies $ a(1)=-0.295227,$ $  a(2)=-0.086086,$ and $ a'(r)>0,$
whereas $ r^2a(r)\big|_{r=1}
    =
    -0.295227,$
 $   r^2a(r)\big|_{r=2}
    =
    -0.344345,$ and $
    \bigl(r^2a(r)\bigr)'<0 .$
Numerical evaluation of the ordered helicity integrals gives
\begin{equation}
    H_{GG}
    =
    -2.6093644,
    \qquad
    H_{HH}
    =
    1.09171\times10^{-4},
    \label{eq:example-self-helicities}
\end{equation}
whose signs agree with the directions of the corresponding radial shears (see equation just below Eq.~\eqref{eq:HGG-integrated-shear}).  The smallness of \(H_{HH}\) follows from the magnetic
participation factor, $  -0.02263
    \lesssim
    \kappa(r)
    \lesssim
    -0.00738,$
since \(H_{HH}\) is weighted quadratically by \(\kappa(s)\kappa(r)\): the conjugate sector
carries very little of the observable magnetic field in this solution.  The mutual
contribution is \(2H_{GH}=-0.2018921\), so that
\begin{equation}
    H_M
    =
    H_{GG}+H_{HH}+2H_{GH}
    =
    -2.8111473.
    \label{eq:example-total-helicity}
\end{equation}
The helicity of this configuration is thus dominated by the accumulated radial pitch shear of the \(G\) sector.
More specifically, the negative value of \(H_M\) arises mainly from the radial variation of the dominant principal magnetic direction, while the weakly participating \(H\) sector and the mutual term provide only subleading contributions.  The total helicity should therefore not be interpreted here primarily as mutual winding between two helical flux families; it mainly records the internal radial reorientation of the \(G\)-sector flux.  This identifies the \(G\)-sector pitch profile as the dominant geometrical carrier of helicity in the reconstructed solution.

\subsection{Winding lattice and dual flux directions}
\label{subsec:winding-lattice-helicity}

We now connect the continuous helicity to the integer winding classes introduced in
\S\ref{subsec:principal-sector-winding}.  Suppose a sector magnetic line closes on a
resonant torus \(T^{2}_{r_{0}}\), with homology class
$ [\gamma_{I}]
        =
        m_{I}[S^{1}_{\phi}]
        +
        n_{I}[S^{1}_{\chi}],$ for $ I=G,H,$
and winding vector
$       w_{I}
        :=
        (m_{I},n_{I})
        \in
        H_{1}(T^{2},\mathbb Z)
        \simeq
        \mathbb Z^{2}.$
The product structure \([r_{1},r_{2}]\times T^{2}\) gives a canonical radial identification of
the homology groups of the nested tori, and \(I_{GH}\) denotes the intersection pairing after
this transport to a common reference torus.  With \(d\phi\wedge d\chi>0\) and
\([S^{1}_{\phi}]\cdot[S^{1}_{\chi}]=+1\), the torus intersection
pairing~\citep{Hatcher2002} is
\begin{equation}
        I_{GH}
        :=
        [\gamma_{G}]
        \cdot
        [\gamma_{H}]
        =
        \omega(w_{G},w_{H})
        =
        m_{G}n_{H}
        -
        n_{G}m_{H},
        \label{eq:intersection-pairing-helicity}
\end{equation}
with \(I_{HG}=-I_{GH}\).  It counts, with sign, how many times the two closed helical curves
cross on the torus.

The flux increment associated with a winding class is not parallel to the winding vector
itself.  From
\begin{equation}
\frac{2\pi}{L_{\chi}}
r\frac{\mathcal B_{\chi}}{\mathcal B_{\phi}}
=
-\frac{d\Phi_{r\phi}}{d\Phi_{r\chi}},
\label{eq:pitch-flux-relation}
\end{equation}
the resonance condition \((2\pi/L_{\chi})\,r\mathcal B_{\chi}/\mathcal B_{\phi}=n/m\) implies
\(d\vec{\Phi}\propto(-n,m)\).  For a radially localized sector with winding vector
\(w_I=(m_I,n_I)\) we may therefore write
\(\Delta\vec{\Phi}_{I}=\varphi_{I}(-n_I,m_I)\), with \(\varphi_I\) a signed flux amplitude,
and it follows directly that
\begin{equation}
\omega
\left(
\Delta\vec{\Phi}_{G},
\Delta\vec{\Phi}_{H}
\right)
=
\varphi_{G}\varphi_{H}
\left[
(-n_G)m_H
-
m_G(-n_H)
\right]
=
\varphi_{G}\varphi_{H}I_{GH}.
\label{eq:flux-intersection-relation}
\end{equation}
The antisymmetric pairing of flux increments thus reproduces the intersection pairing of the
corresponding winding classes; the direction \((-n,m)\) is the flux direction dual to the
winding class \((m,n)\).  The same canonical antisymmetric form therefore appears in two
representations,
\begin{equation}
        \boxed{
        \begin{aligned}
        \omega
        \left(
        \vec{\Phi},
        d\vec{\Phi}
        \right)
        &:
        \quad
        \text{continuous flux-plane pairing},
        \\
        \omega(w_{G},w_{H})
        &:
        \quad
        \text{integer winding-lattice pairing}.
        \end{aligned}
        }
        \label{eq:continuous-discrete-omega}
\end{equation}

\subsection{Formal localized-shell and single-flux-family limits}
\label{subsec:localized-intersection-limit}
We now take a formal distributional limit of the helicity decomposition.  It is a
\emph{kinematic} limit of the helicity functional, taken to expose the pairing in its
simplest form; it is not a solution of the locking relation, and no claim is made that a
smooth principal-locked configuration reduces to it.

Suppose the two sector fluxes are concentrated near distinct resonant radii \(r_{G}\) and
\(r_{H}\):
\begin{equation}
        d\vec{\Phi}_{I}
        =
        \Delta\vec{\Phi}_{I}\,
        \delta(r-r_I)\,dr,
        \qquad
        \Delta\vec{\Phi}_{I}
        =
        \varphi_I(-n_I,m_I),
        \qquad
        I=G,H.
        \label{eq:localized-H-flux}
\end{equation}
Each sector then contributes a single flux increment, so its self-helicity vanishes,
\(H_{GG}=H_{HH}=0\), and the flux-plane trajectory reduces to the two-step path of
Fig.~\ref{fig:fluxplane}(b).  Using the radially ordered form together with
\(\omega(\Delta\vec{\Phi}_G,\Delta\vec{\Phi}_H)=\varphi_G\varphi_H I_{GH}\), one obtains, for
either radial ordering,
\begin{equation}
        \boxed{
        H_M
        =
        2H_{GH}
        =
        -
        \operatorname{sgn}(r_H-r_G)\,
        I_{GH}\,
        \varphi_G\varphi_H.
        }
        \label{eq:helicity-intersection-relation}
\end{equation}
Both \(I_{GH}\) and \(\operatorname{sgn}(r_H-r_G)\) change sign under \(G\leftrightarrow H\),
so their product is symmetric, as a mutual-helicity contribution must be.  The intersection
number supplies the discrete geometric coefficient; the signed fluxes and their radial
ordering supply its continuous weight.  If \(r_G=r_H\), the ordering must be specified by a
radial push-off or an equivalent framing prescription.  The resulting quantity is the cross
contribution selected by the principal decomposition, and it should be identified with a
three-dimensional Gauss linking number only after an ambient embedding and a framing
prescription have been fixed.

To repeat the caveat, since Eq.~\eqref{eq:helicity-intersection-relation} is the most
quotable formula in this section: the delta-shell model is a kinematic limit of the helicity
functional, and its smooth realizability within the principal-locked family is not
established here.

\vspace{.2cm}
For a single flux family localized on one resonant surface,
\(d\vec{\Phi}_{I}=\Delta\vec{\Phi}_{I}\,\delta(r-r_{I})\,dr\), one has
\(\omega(\Delta\vec{\Phi}_{I},\Delta\vec{\Phi}_{I})=0\) and hence \(H_{II}=0\).  More
generally, if the flux direction is constant throughout the rope,
\(d\vec{\Phi}(r)=f(r)\,\vec v\,dr\) for a fixed vector \(\vec v\), the flux-plane trajectory
is a straight line and \(H_{M}=0\).

The generalized magnetic helicity defined here therefore measures radial shear of the winding
direction together with the ordered coupling between distinct flux families.  It is not the
framed self-linking helicity of an individual thin tube, which would have the form
\(H_{\mathrm{self}}=\operatorname{SL}\,\varphi^{2}\), with a self-linking number
\(\operatorname{SL}\) that requires an additional framing~\citep{MoffattRicca1992} and is not
fixed by the winding class \((m,n)\) alone.

\subsection{Conservation on the stationary periodic annulus}
\label{subsec:stationary-helicity-conservation}

Write the total field~\eqref{eq:F-stationary-compact-form} as \(F=dt\wedge E+\mathscr B\),
with \(E=-k_{1}\,d\phi+k_{2}\,d\chi\) closed, \(dE=0\).  A spacetime potential may be chosen as $\mathcal A
        =
        \mathscr A_{0}
        +
        tE,$
so that \(d\mathcal A=\mathscr B+dt\wedge E=F\).  The magnetic two-form is stationary,
\(\partial_{t}\mathscr B=0\), but the loop part of the spatial potential evolves,
\(\partial_{t}\mathscr A=E\), so the inner-boundary periods satisfy
\begin{equation}
        \dot P_{\phi}
        =
        \oint_{S^{1}_{\phi}}E
        =
        -2\pi k_{1}, \qquad
        \dot P_{\chi}
        =
        \oint_{S^{1}_{\chi}}E
        =
        L_{\chi}k_{2}.
        \label{eq:Pchi-dot}
\end{equation}
The magnetic strip fluxes are stationary, \(\dot\Phi_{r\phi}=\dot\Phi_{r\chi}=0\).  The raw
Chern--Simons integral therefore \emph{is not} conserved:
$\frac{dH_{0}}{dt}
        =
        \int_{V}
        E\wedge\mathscr B
        =
        2\pi k_{1}\Phi_{r\chi}
        +
        L_{\chi}k_{2}\Phi_{r\phi}
        \neq 0 .$
At the same time
\(\frac{d}{dt}(P_{\phi}\Phi_{r\chi}-P_{\chi}\Phi_{r\phi})
=-2\pi k_{1}\Phi_{r\chi}-L_{\chi}k_{2}\Phi_{r\phi}\), and the two contributions cancel
exactly, so that
\begin{equation}
        \frac{dH_{M}}{dt}=0.
        \label{eq:canonical-helicity-conserved}
\end{equation}
Thus \(H_M\), but not the raw Chern--Simons integral, is time independent on the stationary periodic annulus: the bulk \(\boldsymbol E\cdot\boldsymbol B\) contribution is cancelled by the loop-emf terms. This domain-specific balance is not a general helicity-conservation theorem and does not carry over unchanged to open or line-tied cylinders.
It is a balance between a bulk term and a boundary
term that happens to be exact for this stationary solution on this domain, and it is the
explicit realization, in the two-cycle annular geometry, of the standard helicity balance
between bulk \(\boldsymbol E\cdot\boldsymbol B\) and loop-voltage or boundary
contributions~\citep{Boozer1986,JensenChu1984,Boozer2024}.  In an open or line-tied cylinder
the corresponding contribution appears instead as helicity \emph{transport} through the end
boundaries, and the same conservation statement does not follow automatically: one must then
work with a relative helicity and account for the boundary flux
explicitly~\citep{BergerField1984,FinnAntonsen1985}.

Finally, \(H_{M}\) is a continuous conserved functional, \(H_{M}\in\mathbb R\).  It is not in
general quantized, because the radial strip fluxes \(\varphi_{I}\) are continuous.  The
intersection pairing \(I_{GH}=m_{G}n_{H}-n_{G}m_{H}\in\mathbb Z\) is integer valued, and in
the formal localized limit the two are related by
Eq.~\eqref{eq:helicity-intersection-relation}; but the helicity remains flux weighted, and
therefore continuous, unless a separate physical flux-quantization condition is imposed.

\section{Discussion}
\label{sec:discussion}

A stationary flux rope with
\(\boldsymbol E\cdot\boldsymbol B\neq0\) cannot be represented by a
single rank-two electromagnetic field.  Its rank-four field instead
admits a local principal decomposition into two mutually orthogonal
rank-two contributions, with the parallel electric field arising from
their cross-sector coupling.  For the stationary, radially dependent
cylindrical pair studied here, the homogeneous Maxwell equations impose
the additional locking relation~\eqref{eq:C-from-A-B}: once the magnetic
pitch profile and the two electric drives are specified, the
complementary-sector amplitude and radial frame mixing are fixed
pointwise.

The results have different levels of generality.  
The existence of the two principal sectors is a local algebraic property of any rank-four electromagnetic field on a Lorentzian four-manifold.  
By contrast, the locking relation~\eqref{eq:C-from-A-B} and the locally invertible reconstruction map~\eqref{eq:locking-map-jacobian} depend on the stationary cylindrical ansatz of \S\ref{subsec:stationary-principal-pair}.  
The winding and helicity results require the further axial identification \(\chi\sim\chi+L_\chi\).  
This separation is important: neither the cylindrical locking nor the periodic-annulus topology follows from the principal decomposition alone.

The completed field is generically current carrying, matter supported
and externally driven.  Its current is fixed by the inhomogeneous
Maxwell equation, while its realization requires radial stress, a
parallel non-ideal response and an energy sink for the electromagnetic
power supplied through the boundaries.  The Ohmic response fixes a
current--field relation and the associated dissipation, whereas
isotropic pressure or mechanical stress may provide the radial force
balance.  These are constitutive choices, not unique closures.  The explicit
constant-conductivity solution of
\S\ref{subsec:explicit-driven-solution} demonstrates that the locking
condition, Lorentzian signature, nonzero pitch shear and non-negative
pressure can hold simultaneously on a finite annulus.

The two principal magnetic directions are orthogonal at each radius,
but their pitches may shear independently across the rope.  This local
sector-plane anholonomy reappears globally in the sector decomposition
of the generalized helicity: \(H_{GG}\) and \(H_{HH}\) are
flux-weighted integrals of the corresponding radial pitch shears.
Their vanishing does not imply local integrability, since
non-monotonic shear may cancel across the annulus.  In the formal
localized-shell limit, the mutual contribution reduces to the
intersection pairing of the two winding classes,
Eq.~\eqref{eq:helicity-intersection-relation}.  The intersection number
provides the discrete coefficient, whereas the fluxes and their radial
ordering provide the continuous weight.

On the stationary periodic annulus, the corrected generalized helicity
is time independent even though
\(\boldsymbol E\cdot\boldsymbol B\neq0\).  This does not mean that the
raw Chern--Simons integral is conserved: its bulk variation is cancelled
by the evolution of the harmonic loop periods.  The result is therefore
a domain-specific balance between bulk electromagnetic work and global
loop-emf terms, not a general theorem that parallel electric fields
preserve magnetic helicity.

Several limitations should be kept explicit.  No dynamical stability
result is established, and kink, tearing and resistive instabilities
remain outside the analysis.  The regular constant-conductivity example
proves non-emptiness of a finite-annulus branch, not global existence
for arbitrary magnetic profiles or extension to the axis or infinity.
Nor is the locking relation asserted for general laboratory or
astrophysical ropes lacking stationarity, cylindrical symmetry or
radial profile dependence.

The most direct setting for the construction is a loop-voltage-driven
plasma column, screw pinch or large-aspect-ratio toroidal model.  Given the observable magnetic profile \((\mathcal B_\phi,\mathcal B_\chi)\) and the two applied electric drives, the inverse map associated with Eq.~\eqref{eq:locking-map-jacobian}, locally on a chosen regular branch, reconstructs the principal variables \((A,B,C,h)\) and hence the two pitch-shear diagnostics.  
The principal sectors are therefore accessible through reconstruction from ordinary electromagnetic data, although they are not separately measurable fields.

For solar and magnetospheric ropes, the local decomposition, and where the stationary cylindrical approximation is adequate also the locking relation, may be transferred. 
The periodic winding and helicity results do not carry over directly.
A line-tied coronal rope does not possess the second periodic cycle used here, so its helicity must instead be treated using relative helicity and explicit boundary transport~\citep{BergerField1984,FinnAntonsen1985,PriorMacTaggart2020}.
Extensions to curved or less symmetric geometries may produce different
locking and winding relations.  
Related non-stationary principal-pair dynamics, including pitch focusing and current concentration, are studied separately by~\citet{KimGeoCollapse2026}.

The central conclusion is therefore model specific but physically
sharp: in a stationary cylindrical non-ideal rope, Maxwell closure
locks the two orthogonal principal contributions, and the radial shear
of their helical directions controls their contribution to the
generalized magnetic helicity on the periodically identified annulus.

\begin{acknowledgments}
\paragraph{Code availability.}
The Python code and numerical outputs used to reconstruct the
constant-\(\sigma\) solution and generate
Fig.~\ref{fig:constant-sigma-completion} are available on Zenodo at
\url{https://doi.org/10.5281/zenodo.22119834}.\\
This work was supported by the National Research Foundation of Korea (NRF) grants RS-2026-25483539 (H.K.).
We have used AI (Chat-GPT-5.6) to assist with editorial revision and checking logical consistency.
All AI-assisted suggestions were independently reviewed and revised by the author.
The author is solely responsible for the accuracy, originality, and scientific content of the manuscript.\\
Competing interests: The author reports no conflict of interest.
\end{acknowledgments}


\makeatletter
\def\fps@table{h}
\def\fps@figure{h}
\makeatother

\appendix
\section{The constant-\texorpdfstring{$\sigma$}{sigma} reconstruction in full}
\label{app:constant-sigma-example}

This appendix gives the complete reconstruction underlying
\S\ref{subsec:explicit-driven-solution} and Fig.~\ref{fig:constant-sigma-completion}: the
branch choice, the signature check, the pitch-shear diagnostics, the pressure integration,
and the numerical residuals.

\subsection{Parameters, boundary conditions and normalizations}
\label{app:constant-sigma-setup}

All quantities are dimensionless, in units with \(\mu_{0}=\epsilon_{0}=c=1\) and with the
inner radius as the length unit.  Collected in one place, the input data are:

\begin{itemize}
\item \emph{Domain}: the annulus \(1\leq r\leq2\), with radial normalization \(r_{0}=1\).
The axis is excluded, as required by \S\ref{subsec:global-support}.
\item \emph{Ohmic response}: a medium at rest with constant scalar conductivity
\(\sigma=0.2\), obeying \(\boldsymbol j_{e}=\sigma\boldsymbol E\).  This fixes the current,
magnetic profile and dissipation.
\item \emph{Force support}: isotropic plasma pressure with the boundary condition
\(p(2)=0\).  Mechanical conductor support is the alternative benchmark and is not used for
this explicit equilibrium.
\item \emph{Electric-drive data}: \(k_{1}=0.1\) and \(k_{2}=0.2\).  The former gives
\(\mathcal E_{\phi}=-2\pi k_{1}\), whereas the latter is an axial drive before
compactification.  When the periodic identification is imposed for the helicity calculation,
it gives \(\mathcal E_{\chi}=L_{\chi}k_{2}\).  Both drives are nonzero, so the configuration
is externally maintained.
\item \emph{Magnetic boundary data}: the background axial field
\(\mathcal B_{\chi0}=1\) at \(r=r_{0}\), and the enclosed-current coefficient \(I_{0}=0.3\)
in Eq.~\eqref{eq:electromagnet-explicit-profile}.
\item \emph{Axial period} (used only for the helicity evaluation of
\S\ref{subsec:self-helicity-radial-shear}): \(L_{\chi}=2\pi\).
\item \emph{Branch selection}: the root of the quadratic reconstruction equation below is specified in Eq.~\eqref{eq:app-a-regular}, which is the one remaining regular across the whole annulus.
\end{itemize}

\noindent
With these choices the magnetic components~\eqref{eq:electromagnet-explicit-profile} are
\begin{equation}
    \boxed{
    \mathcal B_\phi(r)
    =
    0.02r+\frac{0.3}{r},
    \qquad
    \mathcal B_\chi(r)
    =
    1+0.02\ln r ,
    }
    \label{eq:app-magnetic-profile}
\end{equation}
which satisfy the constant-\(\sigma\) equations \(\mathcal B_\chi'=\sigma k_1/r\) and
\((r\mathcal B_\phi)'=\sigma k_2 r\) identically.

\subsection{Algebraic reconstruction}
\label{app:constant-sigma-reconstruction}

Introduce
\begin{equation}
    Z(r)
    \equiv
    r\mathcal B_\phi(r) \mathcal B_\chi(r)-k_1k_2, \qquad
    L(r)
    \equiv
    r^2\left[
        \mathcal B_\chi^2(r)-\mathcal B_\phi^2(r)+k_2^2
    \right]-k_1^2 .
    \label{eq:app-L}
\end{equation}
The normalized pitch \(a(r)=A(r)/B(r)\) of Eq.~\eqref{eq:normalized-pitch-a} then obeys the
quadratic reconstruction equation $r^2 Z a^2-La-Z=0 ,$
whose branch remaining regular throughout the annulus is
\begin{equation}
    a(r)
    =
    \frac{
        L(r)-\sqrt{L^2(r)+4r^2Z^2(r)}
    }{
        2r^2Z(r)
    } .
    \label{eq:app-a-regular}
\end{equation}
Once \(a(r)\) is determined, the remaining variables follow from \(A(r)=a(r)B(r)\),
\begin{equation}
    B(r)
    =
    \frac{
        r\mathcal B_\chi(r)-r^2a(r)\mathcal B_\phi(r)
    }{
        1+r^2a^2(r)
    },
    \label{eq:app-B-reconstruction}
\end{equation}
and \(C(r)\), \(h(r)\) from the locking relation~\eqref{eq:C-from-A-B}.  Here the
undecorated \(B(r)\) is the coframe reconstruction variable and should not be confused with
the observable magnetic components \(\mathcal B_\phi\) and \(\mathcal B_\chi\).

Numerical evaluation over \(1\leq r\leq2\) gives
\begin{align}
    -0.29523
    &\leq a(r)\leq-0.08609,
    \qquad
    1.00673
    \leq B(r)\leq2.03289,
    \label{eq:app-B-range}
    \\
    -0.14532
    &\leq C(r)\leq-0.08068,
    \qquad
    0.09144
    \leq h(r)\leq0.15576 .
    \label{eq:app-h-range}
\end{align}
Substituting back into the original algebraic relations gives a maximum residual
\(\max_{i,r}|\mathcal R_i(r)|\lesssim10^{-15}\), that is, machine precision, where
\(\mathcal R_i\) denotes any of the four reconstruction residuals.

\subsection{Regularity and Lorentzian signature}
\label{app:constant-sigma-regularity}

The reconstructed branch satisfies $ \max_{1\leq r\leq2}C^2(r)
    =
    C^2(1)
    \simeq
    0.021117
    <1 ,$
so the frame tilt remains subluminal and the coframe retains Lorentzian signature throughout
the annulus.  Moreover $ D(r)
    \equiv
    B^2(r)\left[1+r^2a^2(r)\right]
    >0 ,$
so no algebraic degeneracy occurs in the principal-plane reconstruction.

\subsection{Radial pitch shear of the two principal sectors}
\label{app:constant-sigma-anholonomy}
For the present reconstruction $q_G$ and $q_H$ in Eq.~\eqref{eq:shear-condition}, numerically
\begin{equation}
    0.02274
    \leq q_G(r)\leq
    0.08376,
    \qquad
    0.003434
    \leq q_H(r)\leq
    0.02705 ,
\end{equation}
so neither vanishes anywhere in the annulus.  Equivalently,
$  a'(r)>0$ and  $ \bigl(r^2a(r)\bigr)'<0$  for $  1\leq r\leq2 .$
Both sectors therefore have radially shearing field planes---each is individually anholonomic---even though their non-closure contributions cancel exactly in the completed Maxwell field \(F=G+H\).  
The opposite signs in $  a'(r)$ and  $ \bigl(r^2a(r)\bigr)'$ are what produce the opposite signs of \(H_{GG}\) and \(H_{HH}\) in Eq.~\eqref{eq:example-self-helicities}.

\subsection{Pressure support}
\label{app:constant-sigma-pressure}

For an isotropic pressure with the outer-boundary condition \(p(2)=0\), the radial force
balance~\eqref{eq:stationary-pressure-balance} reduces, for this Ohmic profile, to
\begin{equation}
    \frac{dp}{dr}
    =
    -\sigma
    \left[
        \frac{k_1}{r}\mathcal B_\chi(r)
        +
        k_2\mathcal B_\phi(r)
    \right],
    \label{eq:app-pressure-equation}
\end{equation}
and using the profiles~\eqref{eq:app-magnetic-profile},
\begin{equation}
    \begin{aligned}
        p(r)
        ={}&
        0.032\ln\left(\frac{2}{r}\right)
        +
        0.0002
        \left[
            (\ln2)^2-(\ln r)^2
        \right]
        +
        0.0004\left(4-r^2\right).
    \end{aligned}
    \label{eq:app-pressure-profile}
\end{equation}
Since \(p'(r)<0\) throughout the annulus, the pressure decreases monotonically outward and
satisfies \(0\leq p(r)\leq p(1)\simeq0.0234768\).


\begin{thebibliography}{}

\bibitem[Berger(1997)]{Berger1997}
Berger, M.~A. 1997
Magnetic helicity in a periodic domain.
\textit{J. Geophys. Res. Space Phys.} \textbf{102} (A2), 2637--2644.

\bibitem[Berger \& Field(1984)]{BergerField1984}
Berger, M.~A. \& Field, G.~B. 1984
The topological properties of magnetic helicity.
\textit{J. Fluid Mech.} \textbf{147}, 133--148.

\bibitem[Bevir \& Gray(1980)]{BevirGray1980}
Bevir, M. \& Gray, J.~W. 1980
Relaxation, flux consumption and quasi-steady-state pinches.
In \textit{Proc. RFP Theory Workshop},
pp. 176--180.
Los Alamos National Laboratory Report LA-8944-C.

\bibitem[Boozer(1986)]{Boozer1986}
Boozer, A.~H. 1986
Helicity content and tokamak applications of helicity.
\textit{Phys. Fluids} \textbf{29}, 4123.

\bibitem[Boozer(2024)]{Boozer2024}
Boozer, A.~H. 2024
Electric field effects during disruptions.
\textit{Phys. Plasmas} \textbf{31}, 102506.

\bibitem[Cain(1983)]{Cain1983}
Cain, W.~D. 1983
MAGFOR: a magnetics code to calculate field and forces in twisted
helical coils of constant cross section.
Oak Ridge National Laboratory Report
CONF-831203-63, OSTI 5332651.

\bibitem[Candelaresi et al.(2021)]{Candelaresi2021}
Candelaresi, S., Hornig, G., MacTaggart, D. \& Simitev, R.~D. 2021
On self and mutual winding helicity.
\textit{Commun. Nonlinear Sci. Numer. Simul.} \textbf{103}, 106015.

\bibitem[Cantarella(2000)]{Cantarella2000}
Cantarella, J. 2000
A general mutual helicity formula.
\textit{Proc. R. Soc. Lond. A} \textbf{456}, 2771--2779.

\bibitem[Du et al.(2025)]{Du2025}
Du, C.~X., Fu, H.~S., Cao, J.~B., Grigorenko, E., Chen, Z.~Z.,
Wang, Z., Guo, Z.~Z., Xu, Z.~Y. \& Fu, W.~D. 2025
Particle-to-field energy conversion inside a magnetotail flux rope.
\textit{Geophys. Res. Lett.} \textbf{52}, e2024GL114392.

\bibitem[Filippov et al.(2015)]{Filippov2015}
Filippov, B., Martsenyuk, O., Srivastava, A.~K. \& Uddin, W. 2015
Solar magnetic flux ropes.
\textit{J. Astrophys. Astron.} \textbf{36}, 157--184.

\bibitem[Finn \& Antonsen(1985)]{FinnAntonsen1985}
Finn, J.~M. \& Antonsen, T.~M., Jr. 1985
Magnetic helicity: What is it and what is it good for?
\textit{Comments Plasma Phys. Controlled Fusion} \textbf{9}, 111--126.

\bibitem[Freidberg(2014)]{Freidberg2014}
Freidberg, J.~P. 2014
\textit{Ideal MHD}.
Cambridge: Cambridge University Press.

\bibitem[Gold \& Hoyle(1960)]{GoldHoyle1960}
Gold, T. \& Hoyle, F. 1960
On the origin of solar flares.
\textit{Mon. Not. R. Astron. Soc.} \textbf{120}, 89--105.

\bibitem[Gralla \& Iqbal(2019)]{GrallaIqbal2019}
Gralla, S.~E. \& Iqbal, N. 2019
Effective field theory of force-free electrodynamics.
\textit{Phys. Rev. D} \textbf{99}, 105004.

\bibitem[Gralla \& Jacobson(2014)]{GrallaJacobson2014}
Gralla, S.~E. \& Jacobson, T. 2014
Spacetime approach to force-free magnetospheres.
\textit{Mon. Not. R. Astron. Soc.} \textbf{445}, 2500--2534.

\bibitem[Hatcher(2002)]{Hatcher2002}
Hatcher, A. 2002
\textit{Algebraic Topology}.
Cambridge: Cambridge University Press.

\bibitem[Jensen \& Chu(1984)]{JensenChu1984}
Jensen, T.~H. \& Chu, M.~S. 1984
Current drive and helicity injection.
\textit{Phys. Fluids} \textbf{27}, 2881--2885.

\bibitem[Kim(2026a)]{KimPrincipal2026}
Kim, H.-C. 2026
Matter-seeded electromagnetic principal completion:
anholonomic dressing, kinematic locking and Bianchi closure.
Preprint, Zenodo.
doi:\href{https://doi.org/10.5281/zenodo.21926305}
{10.5281/zenodo.21926305}.

\bibitem[Kim(2026b)]{KimGeoCollapse2026}
Kim, H.-C. 2026
Nonlinear geometric focusing and current-sheet formation in helical magnetic flux ropes.
Preprint, Zenodo.
doi:\href{https://doi.org/10.5281/zenodo.22105749}
{10.5281/zenodo.22105749}.

\bibitem[Lundquist(1950)]{Lundquist1950}
Lundquist, S. 1950
Magneto-hydrostatic fields.
\textit{Ark. Fys.} \textbf{2}, 361--365.

\bibitem[MacTaggart \& Valli(2019)]{MacTaggartValli2019}
MacTaggart, D. \& Valli, A. 2019
Magnetic helicity in multiply connected domains.
\textit{J. Plasma Phys.} \textbf{85}, 775850501.

\bibitem[Moffatt(1969)]{Moffatt1969}
Moffatt, H.~K. 1969
The degree of knottedness of tangled vortex lines.
\textit{J. Fluid Mech.} \textbf{35}, 117--129.

\bibitem[Moffatt \& Ricca(1992)]{MoffattRicca1992}
Moffatt, H.~K. \& Ricca, R.~L. 1992
Helicity and the C\u{a}lug\u{a}reanu invariant.
\textit{Proc. R. Soc. Lond. A} \textbf{439}, 411--429.

\bibitem[Newcomb(1958)]{Newcomb1958}
Newcomb, W.~A. 1958
Motion of magnetic lines of force.
\textit{Ann. Phys.} \textbf{3}, 347--385.

\bibitem[Penrose \& Rindler(1984)]{PenroseRindler1984}
Penrose, R. \& Rindler, W. 1984
\textit{Spinors and Space-Time}, vol.~1:
\textit{Two-Spinor Calculus and Relativistic Fields}.
Cambridge: Cambridge University Press.

\bibitem[Pontin et al.(2011)]{PontinWilmotSmithHornig2011}
Pontin, D.~I., Wilmot-Smith, A.~L., Hornig, G. \& Galsgaard, K. 2011
Dynamics of braided coronal loops: II. Cascade to multiple
small-scale reconnection events.
\textit{Astron. Astrophys.} \textbf{525}, A57.
doi:10.1051/0004-6361/201014544.

\bibitem[Prior \& MacTaggart(2020)]{PriorMacTaggart2020}
Prior, C. \& MacTaggart, D. 2020
Magnetic winding: What is it and what is it good for?
\textit{Proc. R. Soc. A} \textbf{476}, 20200483.

\bibitem[Qu\'eval \& Gottkehaskamp(2015)]{Queval2015}
Qu\'eval, L. \& Gottkehaskamp, R. 2015
Analytical field calculation of modulated double helical coils.
\textit{IEEE Trans. Appl. Supercond.}
\textbf{25} (6), 4901307.
doi:10.1109/TASC.2015.2477377.

\bibitem[Stern(1970)]{Stern1970}
Stern, D.~P. 1970
Euler potentials.
\textit{Am. J. Phys.} \textbf{38}, 494--501.

\bibitem[Taylor(1974)]{Taylor1974}
Taylor, J.~B. 1974
Relaxation of toroidal plasma and generation of reverse magnetic fields.
\textit{Phys. Rev. Lett.} \textbf{33}, 1139--1141.

\bibitem[Taylor(1986)]{Taylor1986}
Taylor, J.~B. 1986
Relaxation and magnetic reconnection in plasmas.
\textit{Rev. Mod. Phys.} \textbf{58}, 741--763.

\bibitem[Titov \& D\'emoulin(1999)]{TitovDemoulin1999}
Titov, V.~S. \& D\'emoulin, P. 1999
Basic topology of twisted magnetic configurations in solar flares.
\textit{Astron. Astrophys.} \textbf{351}, 707--720.

\bibitem[Tominaka et al.(2001)]{Tominaka2001}
Tominaka, T., Okamura, M. \& Katayama, T. 2001
Analytical field calculation of helical coils.
\textit{Nucl. Instrum. Methods Phys. Res. A}
\textbf{459}, 398--411.
doi:10.1016/S0168-9002(00)01026-3.

\bibitem[Uchida(1997)]{Uchida1997}
Uchida, T. 1997
Theory of force-free electromagnetic fields. I. General theory.
\textit{Phys. Rev. E} \textbf{56}, 2181--2197.

\bibitem[Wilmot-Smith et al.(2009)]{WilmotSmith2009}
Wilmot-Smith, A.~L., Hornig, G. \& Pontin, D.~I. 2009
Magnetic braiding and parallel electric fields.
\textit{Astrophys. J.} \textbf{696}, 1339--1351.
doi:10.1088/0004-637X/696/2/1339.

\bibitem[Woltjer(1958)]{Woltjer1958}
Woltjer, L. 1958
A theorem on force-free magnetic fields.
\textit{Proc. Natl Acad. Sci. USA} \textbf{44}, 489--491.

\bibitem[Xiao et al.(2025)]{XiaoPriorYeates2025}
Xiao, D., Prior, C.~B. \& Yeates, A.~R. 2025
Winding and magnetic helicity in periodic domains.
\textit{Proc. R. Soc. A} \textbf{481}, 20240152.
doi:10.1098/rspa.2024.0152.

\bibitem[Yeates et al.(2010)]{YeatesHornigWilmotSmith2010}
Yeates, A.~R., Hornig, G. \& Wilmot-Smith, A.~L. 2010
Topological constraints on magnetic relaxation.
\textit{Phys. Rev. Lett.} \textbf{105}, 085002.
doi:10.1103/PhysRevLett.105.085002.

\bibitem[Zhong et al.(2018)]{Zhong2018}
Zhong, Z.~H., Tang, R.~X., Zhou, M., Deng, X.~H., Pang, Y.,
Paterson, W.~R., Giles, B.~L., Burch, J.~L., Torbert, R.~B. et al. 2018
Evidence for secondary flux rope generated by the electron
Kelvin--Helmholtz instability in a magnetic reconnection diffusion region.
\textit{Phys. Rev. Lett.} \textbf{120}, 075101.

\end{thebibliography}
\end{document}